\documentclass{article}
\usepackage{iclr2027_conference,times}

\usepackage[T1]{fontenc}
\usepackage[utf8]{inputenc}
\usepackage[table,dvipsnames]{xcolor}
\usepackage{graphicx}
\usepackage{booktabs,multirow,array,tabularx,longtable}
\usepackage{threeparttable}
\usepackage{amsmath,amssymb,amsfonts,amsthm,mathtools,bm}
\usepackage{enumitem}
\usepackage{xparse}
\usepackage{wrapfig}
\usepackage{subcaption}
\usepackage{float}
\usepackage{algorithm}
\usepackage{algpseudocode}
\makeatletter
\providecommand*{\theHALG@line}{}
\renewcommand*{\theHALG@line}{\thealgorithm.\arabic{ALG@line}}
\makeatother
\usepackage{microtype}
\usepackage{url}
\usepackage{hyperref}
\usepackage[nameinlink,noabbrev]{cleveref}

\hypersetup{
  hidelinks,
  pdftitle={UniCoMark: Unbiased and Robust Multi-bit LLM Watermarking via Co-design of Error-resilient Recovery and Sampling}
}

\algnewcommand{\algorithmicinput}{\textbf{Input:}}
\algnewcommand{\Input}{\item[\algorithmicinput]}
\algnewcommand{\algorithmicoutput}{\textbf{Output:}}
\algnewcommand{\Output}{\item[\algorithmicoutput]}

\newtheorem{theorem}{Theorem}

\newtheorem{lemma}{Lemma}

\theoremstyle{definition}

\DeclareMathOperator*{\argmin}{arg\,min}

\newcommand{\wt}{\widetilde}
\newcommand{\wh}{\widehat}

\newcommand{\name}{\texttt{UniCoMark}}

\definecolor{SoftGray}{HTML}{6B7280}
\definecolor{FigureBg}{HTML}{F7F8FA}
\definecolor{FigureLine}{HTML}{BFC8D1}
\definecolor{BestValueBg}{HTML}{DCEBE7}
\definecolor{HeatYesBg}{HTML}{DCEBE7}
\definecolor{HeatNoBg}{HTML}{F2F3F5}
\definecolor{HeatPartialBg}{HTML}{E7E6F7}
\colorlet{SecondBestValueBg}{BestValueBg!70}

\newcommand{\bestval}[1]{\cellcolor{BestValueBg}\textbf{#1}}
\newcommand{\secondbestval}[1]{\cellcolor{SecondBestValueBg}#1}
\newcommand{\heatyes}{\cellcolor{HeatYesBg}\checkmark}
\newcommand{\heatpartial}{\cellcolor{HeatPartialBg}{$\triangle$}}
\newcommand{\heatno}{\cellcolor{HeatNoBg}{$\times$}}

\definecolor{AttackMPAC}{HTML}{2F3A4A}
\definecolor{AttackBimark}{HTML}{3A7CA5}
\definecolor{AttackSegment}{HTML}{8E6C8A}
\definecolor{AttackUniCoLight}{HTML}{E67E22}
\definecolor{AttackUniCoStrong}{HTML}{2E8B57}

\newcommand*{\AuthorEmail}[1]{\href{mailto:#1}{#1}}
\author{Yunkai Zhao \qquad Yanxue Jia \qquad Binghui Wang\\
        \normalfont Department of Computer Science\\
        \normalfont Illinois Institute of Technology, Chicago, IL, USA\\
        \normalfont\fontsize{8}{10}\ttfamily
        \AuthorEmail{yzhao155@hawk.illinoistech.edu}\quad
        \AuthorEmail{jiayanxue820@gmail.com}\quad
        \AuthorEmail{bwang70@illinoistech.edu}}
\hypersetup{pdfauthor={Yunkai Zhao, Yanxue Jia, Binghui Wang}}

\title{UniCoMark: Unbiased and Robust Multi-bit LLM Watermarking via
Co-design of Error-resilient Recovery and Sampling}

\iclrfinalcopy

\newcommand*{\CodeURL}{https://github.com/yunrissa/UniCoMark}
\newcommand*{\PaperCodeNote}{%
  \ifx\CodeURL\empty\else
    \space Code is available at \expandafter\url\expandafter{\CodeURL}.%
  \fi}

\begin{document}
\maketitle
\begin{abstract}
Multi-bit watermarking for large language models (LLMs) aims to embed decodable source
identifiers into generated text, but exact and robust recovery remains difficult
while preserving text quality in normal and adversarial settings. We propose
{\name}, which co-designs two tightly coupled components: an embedding--extraction
process for reliable watermark message recovery and a matched sampling process for text
generation. {\name} combines a fixed-length linear code with soft-information
decoding and a sampling rule tailored to the recovery objective. To ensure high text quality, we introduce an unbiasedness constraint into the sampling design, enabling the sampling process to be formulated as an optimal transport problem. We further establish a recovery theorem for {\name}, giving a message-accuracy
bound that characterizes robustness under textual attacks.
Extensive experiments validate the effectiveness of {\name}. In the normal
setting, with 256 tokens generated by base LLMs and a 32-bit payload, {\name} achieves 94.9\% message
accuracy, significantly outperforming the strongest baseline at 60.2\%, while
also attaining lower perplexity (10.10 vs. 11.22). Under adversarial conditions,
{\name} remains highly robust: for a 512-token sequence and a 32-bit payload, it
achieves 88.0\% message accuracy under 15\% token-level mixed edits and 87.7\%
under 30\% sentence-level mixed edits, exceeding the best baseline by 64.3\% and
52.1\%, respectively.\ifdefined\PaperCodeNote\PaperCodeNote\fi
\end{abstract}

\section{Introduction}
Large language models (LLMs)~\citep{achiam2023gpt, team2024gemma, touvron2023llama, bai2023qwen}
are increasingly used to generate public-facing text, creating new needs for
provenance, accountability, and attribution~\citep{pudasaini2025survey}.
Inference-time watermarking addresses this need by modifying autoregressive
sampling so that generated text carries a recoverable signal, without retraining
the model~\citep{cox2002digital, liu2024survey, zhao2025sok, liang2026watermarking}. While early work
mainly studies zero-bit detection (i.e., determining whether a text contains a watermark)~\citep{kirchenbauer2023watermark, dathathri2024scalable},
many applications, including tracing leaked outputs, distinguishing deployment endpoints, and user-level attribution, require multi-bit watermarking, where the detector recovers a
source identifier or other payload from the generated text~\citep{klasen2024invisible, fernandez2023three, yoo2023robust, feng2025bimark, qu2025provably}.

Multi-bit watermarking is harder than zero-bit detection: the detector must recover
the encoded message from a large message space, and text perturbations can corrupt the watermark information needed for exact recovery~\citep{fernandez2023three}. Therefore, {\em message accuracy}, which measures the fraction of messages that can be exactly recovered, is a key metric for evaluating multi-bit watermarking.
A multi-bit watermarking design should achieve multiple properties simultaneously: i) {\bf effectiveness} (i.e., achieving high message accuracy without attacks), ii) {\bf robustness} (i.e., remaining high message accuracy under textual attacks such as word insertion, deletion, substitution, and their combinations) and iii) {\bf unbiasedness} (i.e., preserving the host LLM's native sampling distribution %
\citep{hu2023unbiased, dathathri2024scalable}).
Existing designs  satisfy only partial properties; see Table \ref{tab:intro-method-heatmap} for more details.
\begingroup
Achieving all three properties simultaneously is challenging. Under textual attacks, the detector must distinguish the true message from competing messages by accumulating message-dependent evidence across surviving token observations. This requires a sequence-level recovery objective, whereas the generator controls only one token at
each step. Meanwhile, unbiasedness constrains the marginal distribution of each sampled token, preventing the generator from simply forcing tokens to match the encoded message. Therefore, the recovery objective must both aggregate evidence across the sequence and decompose into local terms that can guide generation while preserving the host distribution.
\endgroup

\begin{wraptable}{r}{0.51\textwidth}
\centering
\vspace{-4mm}
\footnotesize
\caption{Comparison with prior work. ``Focus'' denotes embedding--extraction (E), sampling (S), or joint (E+S) design. ``Effective''/``Robust'' indicate high message accuracy without/under attacks; ``Unbiased'' indicates preservation of the host distribution. $\checkmark$: satisfied; $\triangle$: partial; $\times$: not satisfied.}
\vspace{-2mm}
\label{tab:intro-method-heatmap}
\setlength{\tabcolsep}{2pt}
\renewcommand{\arraystretch}{1.08}
\resizebox{\linewidth}{!}{%
\begin{tabular}{@{}lcccc@{}}
\toprule
Method & Focus & Effective & Robust & Unbiased \\
\midrule
MPAC~\citep{yoo2023robust} & -- & \heatno & \heatpartial & \heatno \\
SegMark~\citep{qu2025provably} & E & \heatpartial & \heatyes & \heatno \\
BiMark~\citep{feng2025bimark} & S & \heatpartial & \heatpartial & \heatyes \\
{XMark~\citep{xu2026xmark}} & {E} & \heatpartial & \heatpartial & \heatno \\
{\name} & E+S & \heatyes & \heatyes & \heatyes \\
\bottomrule
\end{tabular}
}
\vspace{-4mm}
\end{wraptable}

We propose {\name} to address these challenges through a co-design of embedding-extraction
and sampling.
Our key insight is to formulate the evidence to distinguish candidate messages as an additive decoding metric. The detector accumulates this metric over the observed text, while each per-token term  provides a local sampling objective at the corresponding generation step. Thus, recovery and sampling optimize the same mismatch: the detector uses its accumulated value to recover the message, while the sampler minimizes its per-token contribution under the unbiasedness constraint.

To realize this design, we encode the payload as an error-correcting codeword and define an additive candidate-message decoding metric that accumulates seed-routed token-label evidence across the observed text. This construction enables complete message recovery even when some observations are corrupted or removed. Since the decoding metric decomposes over token positions, the contribution of each sampled token becomes a Hamming mismatch between its token label and the corresponding target label. At generation time, our label-level optimal-transport sampler minimizes the expected Hamming mismatch while preserving the host-induced token-label marginal.
Thus, the recovery objective directly induces the sampling objective used during generation.
 We further rigorously analyze  message accuracy of \name\ by bounding the exact-recovery error probability, capturing the joint effects of payload size, codeword separation, sampling-induced noise, and textual attacks.

Across two base LLMs and two datasets, \name\ consistently outperforms baselines in message accuracy while preserving downstream quality. With 256 generated tokens and a 32-bit payload, it achieves 94.9\% message accuracy at PPL 10.10, versus 60.2\% (PPL 11.22) for the strongest baseline and 35.0\% (PPL 10.58) for the unbiased baseline on Llama-3.1-8B and C4 RealNewsLike.
Under textual attacks, \name\ remains robust for 32-bit messages at a generation length of 512 tokens, achieving 88.0\% message accuracy under 15\% token-level mixed edits and 87.7\% under 30\% sentence-level mixed edits, exceeding the best baseline by 64.3\% and 52.1\%, respectively.

\noindent {\bf Contributions.} We summarize the main contributions below.
\begin{enumerate}[nosep,leftmargin=*]
\vspace{-2mm}
    \item We design \name, a multi-bit watermarking scheme that co-designs embedding--extraction and generation-time sampling to achieve effectiveness, robustness, and unbiasedness.

    \item We bound \name's exact-recovery error probability, capturing the effects of payload size, codeword separation, sampling noise, and textual attacks.

    \item Experiments show effective and robust message recovery of {\name} across both benign and adversarial settings while preserving text quality.
\end{enumerate}

\vspace{-2mm}
\section{Background}
\label{sec:background}
\vspace{-2mm}

\noindent {\bf Autoregressive LLM and inference-time watermarking.}
Let \(\mathcal V\) denote the token vocabulary. When distinguishing a stochastic
quantity from its realization, we use uppercase letters for random variables and
lowercase letters for realized values. Given the prefix \(t_{1:i-1}\)
and the prompt, an autoregressive LLM defines the next-token
distribution $P_i(t)=\Pr(T_i=t\mid t_{1:i-1},\text{prompt}), \, t\in\mathcal V $.
At a fixed generation position, we also write this distribution as \(P_T\).
Inference-time watermarking leaves the model weights unchanged and modifies only
the sampling step, so that the final token sequence can later be tested for a
watermark or decoded into an embedded message. \\
Following prior inference-time watermarking schemes
~\citep{feng2025bimark,dathathri2024scalable,kirchenbauer2023watermark},
each generation step uses a detector-reproducible seed computed by a
secret-keyed hash of the preceding \((n-1)\)-token prefix: $s_i = F_{\mathrm{key}}(t_{i-n+1},\ldots,t_{i-1})$,
where \(F_{\mathrm{key}}\) denotes a hash function instantiated with the secret key $\mathrm{key}$. We use \(S_i\)
to denote the corresponding seed random variable with realization  \(s_i\).
The generator uses \(s_i\) to determine the local watermark target for \(t_i\),
and detector recomputes the same seed from the observed text and the key.
\vspace{-2mm}

\noindent {\bf Multi-bit watermarking.}
In multi-bit watermarking, the sampler uses the prompt, the secret key, and a
watermark message \(m\) to generate
\(\hat t_{1:L}\leftarrow \mathrm{Sample}(\mathrm{prompt},\mathrm{key},m)\).
The detector receives only \(\hat t_{1:L}\) and the key, and outputs
\(\hat m=\mathrm{Dec}_{\mathrm{key}}(\hat t_{1:L})\), with the goal of
\emph{exact recovery} \(\hat m=m\), possibly after textual attacks or other
advanced attacks such as paraphrasing.
\vspace{-2mm}

\noindent {\bf Unbiased watermarking.}
Though the sampler may
depend on seed and  message, the token marginal averaged over the seed
matches the host distribution, i.e., $\mathbb E_{S_i}\!\left[P_{T\mid {S_i},m}(t)\right]=P_T(t), \forall t\in\mathcal V.$

\vspace{-2mm}
\section{\name}
\vspace{-2mm}
\subsection{Overview}

\begin{wrapfigure}{r}{0.5\textwidth}
\vspace{-5mm}
    \centering
    \includegraphics[width=\linewidth]{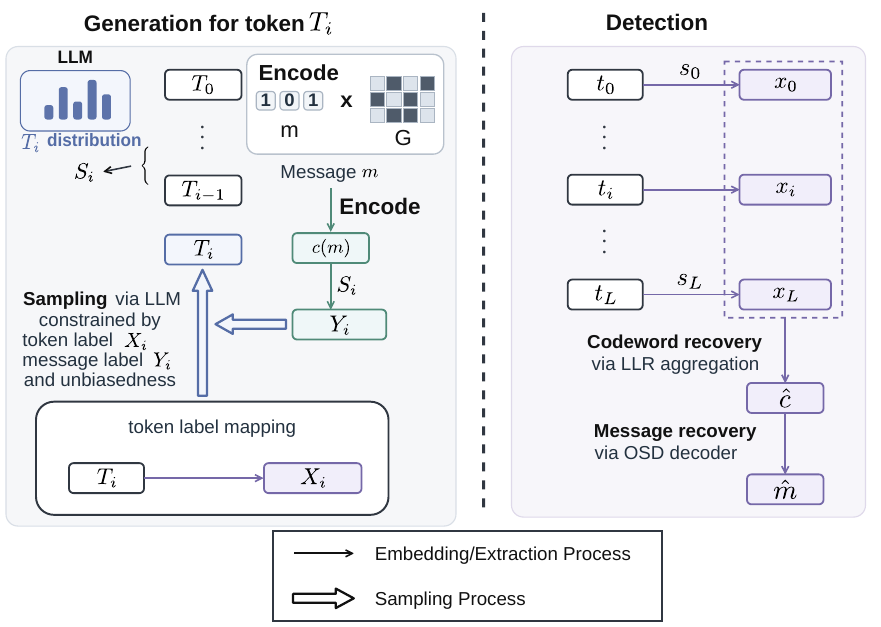}
    \caption{Workflow of \name}
    \label{fig:overview}
    \vspace{-5mm}
\end{wrapfigure}

\begingroup

The workflow of \name\ is shown in Figure~\ref{fig:overview}. Single-line
arrows represent embedding--extraction, and double-line arrows represent
sampling. {The generator knows the LLM's next-token distribution,
whereas the detector receives only the text and secret key. Our co-design
therefore first specifies embedding--extraction rules that do not require
these probabilities, then addresses distribution-dependent sampling.
The rules define an additive decoding metric whose per-token terms
determine the sampling objective under the unbiasedness constraint.}

We first encode the message \(m\) as a fixed error-correcting codeword
\(c(m)\)~\citep{lin2001error}. To generate the \(i\)-th token \(T_i\), a seed
random variable \(S_i\) is derived from its prefix. The seed maps coordinates
of \(c(m)\) to a \(k\)-bit message-label random variable \(Y_i\). A fixed
labeling map \(\phi:\mathcal V\rightarrow\{0,1\}^{k}\) assigns each candidate
token \(t\in\mathcal V\) a \(k\)-bit token label; for the sampled token \(T_i\),
we write \(X_i=\phi(T_i)\). Uppercase symbols denote random variables, and
their realizations are denoted by \(s_i\), \(t_i\), \(x_i\), and \(y_i\).

For the detector-readable sequence
\(u_{n:L}=((s_n,t_n),\ldots,(s_L,t_L))\), let
\(x_i=\phi(t_i)\) be the observed token label and let \(y_i(m)\) be the {message label}
determined by candidate message \(m\) and seed \(s_i\). We define the
candidate-message decoding metric
\vspace{-2mm}
\begin{equation}
\label{eq:metric-ot-sequence-loss}
D(u_{n:L};m)
=
\sum_{i=n}^{L} d_H\!\left(x_i,y_i(m)\right),
\end{equation}
where \(d_H\) denotes Hamming distance. The metric accumulates the mismatch
between the observed text and a candidate message, with a smaller value
indicating stronger agreement. Its routed-bit expansion and connection to the
recovery margin are given in Appendix~\ref{app:metric-ot}.

Eq.~\eqref{eq:metric-ot-sequence-loss} provides the connection between
recovery and sampling. The detector uses its accumulated value to compare
complete messages, while its contribution at position \(i\),
\(d_H(X_i,Y_i)\), provides the sampling cost at that generation step.
Therefore, the recovery criterion directly determines the objective optimized
by the sampler under the unbiasedness constraint.

\vspace{-1mm}
\noindent\textbf{(1) Embedding and Extraction.}
The fixed codeword provides a common recovery target for all token
observations. Seed-dependent routing maps each token label to selected
codeword coordinates, distributing repeated observations across the text.
During detection, the same seeds and token labels are reconstructed and
aggregated into coordinate-wise relative log-likelihood ratios
(LLRs)~\citep{fossorier1995soft}. Local edits only corrupt/remove  part of
these observations, while  remaining evidence continues to support the
same codeword. The decoder uses the relative LLRs to recover the  message.

\vspace{-1mm}
\noindent\textbf{(2) Sampling.}
At each position, the host next-token distribution fixes the marginal
distribution of \(X_i\), but leaves freedom in how \(X_i\) is coupled with
\(Y_i\). Our label-level optimal-transport sampler selects the coupling that
minimizes
\(\mathbb{E}[d_H(X_i,Y_i)]\), the expected per-token contribution to
Eq.~\eqref{eq:metric-ot-sequence-loss}, while preserving the required
host-induced marginal.

\endgroup

\vspace{-2mm}
\subsection{Embedding and Extraction}
\label{sec:coding_decoding_protocol}

\begin{wrapfigure}{r}{0.5\textwidth}
\vspace{-5mm}
    \centering
    \includegraphics[width=\linewidth]{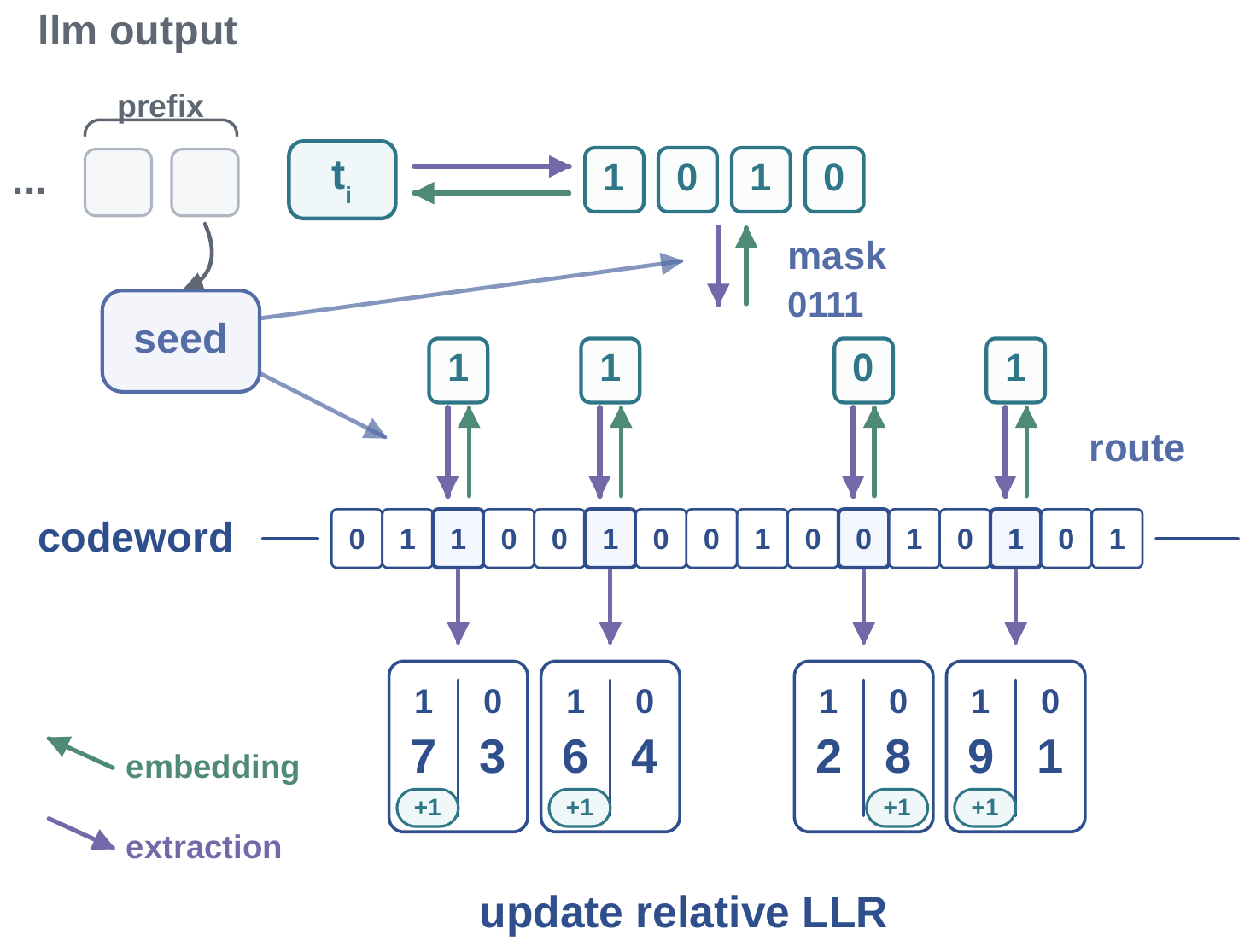}
    \caption{Embedding--Extraction Process. Green
    arrows show the embedding after encoding: routed bits are masked into a {message label}. Purple %
    arrows show the extraction before decoding: token labels are unmasked, routed back to codeword coordinates, and accumulated as relative LLRs.
    }
    \label{fig:protocol}
    \vspace{-8mm}
\end{wrapfigure}

We detail the embedding and extraction processes in this section, which are
illustrated in Figure~\ref{fig:protocol}.

\subsubsection{Embedding}

\noindent {\bf Error-Correcting Code.}
We use a fixed-length binary linear ECC~\citep{lin2001error}:
$c(m)=mG\in\{0,1\}^{N_c}$ for $m\in\{0,1\}^r$, where $G$ is a binary
generator matrix.

\noindent {\bf Seeds.}
We use the seed \(s_i\) {defined} in Sec.~\ref{sec:background},
and denote
the corresponding random variable by \(S_i\).

\noindent {\bf Token Label.}
Let \(\phi:\mathcal V\to\{0,1\}^k\) be a fixed token-labeling map shared by
the generator and detector. For each token \(t\in\mathcal V\),
\(\phi(t)\) is its \(k\)-bit token label. %
\(\phi\) is fixed across the
 generation positions, seeds, and messages, and we use a hash function to instantiate it. In practice, \(k\) is small, typically \(k<8\), as limited next-token entropy
makes larger labels offer little extra benefit.

For the sampled token \(T_i\) at position \(i\), we write its token-label %
as
$X_i:=\phi(T_i)$.
Our key idea is that the \(k\) bits of this token label carry information about certain coordinates of the codeword. Therefore, at the same time, the seed random
variable \(S_i\) determines the indices of these coordinates, denoted as
$
R_{S_i}=(j_{i,1},\ldots,j_{i,k})\in[N_c]^k$.
We will see how to use \(R_{S_i}\) below.

\noindent {\bf Message Label.}
Given the codeword \(c(m)\) and the coordinate indices \(R_{S_i}\) determined
by the seed \(S_i\), the generator obtains
$c(m)_{R_{S_i}}
=
(c(m)_{j_{i,1}},\ldots,c(m)_{j_{i,k}})$ called routed bits,
which is the information that the token \(T_i\) is expected to carry.
Further, to prevent a fixed message  from favoring the same token groups across
contexts, the seed \(S_i\) generates a mask
\(a_{S_i}\in\{0,1\}^k\). Finally, the message-label random variable at position
\(i\) is defined as
$
Y_i :=c(m)_{R_{S_i}}\oplus a_{S_i}
$.
Watermark sampling then chooses the next token so that the token label \(X_i\)
is close to the message label \(Y_i\). The details of the sampling rule are given
in Section~\ref{sec:unbiased-ot-sampling}.

\subsubsection{Extraction}

\noindent {\bf Codeword Recovery.}
Given the token sequence $(t_1,\cdots,t_L)$, for each position $i$, the detector recomputes the seed \(s_i\), from which the detector further obtains the mask \(a_{s_i}\) and the coordinate indices $R_{s_i}=(j_{i,1},\ldots,j_{i,k})\in[N_c]^k$. At the same time, the detector obtains the corresponding token label $\phi(t_i)$ for each token $t_i$, and further removes the mask $a_{s_i}$ from it, obtaining $z_i=\phi(t_i)\oplus a_{s_i}$. We denote the $q$-th bit of $z_i$ as $z_{i,q}$. According to $R_{s_i}$, $z_{i,q}$ carries the codeword coordinate of index $j_{i,q}$. We can see that each codeword coordinate could be carried by multiple tokens. Next, we will show how to recover the codeword by using $\{z_1,\cdots,z_L\}$.

For each coordinate of the codeword, we do not immediately convert to a hard
bit as in SegMark~\citep{qu2025provably}. Instead, we keep a relative Log-Likelihood Ratio (LLR) that reflects both the majority value and its
reliability. %
Specifically, for each coordinate index \(\ell\in[N_c]\), we define
\begin{equation}
\begin{aligned}
N_\ell(1)=\#\{(i,q):j_{i,q}=\ell,\ z_{i,q}=1\},
\qquad
N_\ell(0)=\#\{(i,q):j_{i,q}=\ell,\ z_{i,q}=0\}.
\end{aligned}
\end{equation}
If each bit observation is approximated as independent with the same effective error rate, then the coordinate-level LLR is proportional to \(N_\ell(1)-N_\ell(0)\) (\emph{See Lemma~\ref{lem:osd-bsc-llr} in Appendix~\ref{app:osd-llr} for the derivation}).
We therefore define $\lambda_\ell=N_\ell(1)-N_\ell(0)$ and obtain $\lambda=(\lambda_1,\ldots,\lambda_{N_c})\in\mathbb Z^{N_c}$. If $\lambda_\ell$ is positive, the $\ell$-th coordinate will be decided as $1$, otherwise $0$, with a reliability of $|\lambda_\ell|$.

\noindent {\bf Message Recovery.}
The vector \(\lambda\) is then used as a soft observation of the codeword. For each index \(\ell\), the sign of \(\lambda_\ell\) gives a tentative bit value
\(\hat c_\ell=\mathbf{1}\{\lambda_\ell>0\}\), while its magnitude
\(\rho_\ell=|\lambda_\ell|\) indicates the corresponding reliability.
We recover the message by applying ordered statistics decoding (OSD)~\citep{fossorier1995soft} to the soft observation:
$
\hat m=\mathrm{Dec}_{\mathrm{OSD}}(\lambda).
$
In brief, OSD uses the reliabilities \(\rho_\ell\) to prioritize more reliable coordinates and searches over low-order corrections on {selected reliable codeword positions}. The resulting valid codeword is then mapped back to the recovered message \(\hat m\). Details are provided in Appendix~\ref{app:osd-llr}.

\begingroup
\textbf{\emph{Remark}.}
The OSD decoder returns a candidate message for \emph{any} input, including text
not containing a watermark (i.e., \emph{False Attribution}). Therefore, in some
scenarios where the detector does not know whether the input is watermarked
beforehand, we additionally apply a watermark-presence test after recovery:
the detector accepts \(\hat m\) only when the minimum normalized decoding metric
among the OSD candidates does not exceed a calibrated threshold, and returns
\(\bot\) otherwise (see Appendix~\ref{app:false-attribution-rejection}).
\endgroup

\subsection{Unbiased Sampling}
\label{sec:unbiased-ot-sampling}

\begin{wrapfigure}[17]{r}{0.43\textwidth}
\vspace{-5mm}
    \centering
    \includegraphics[width=\linewidth]{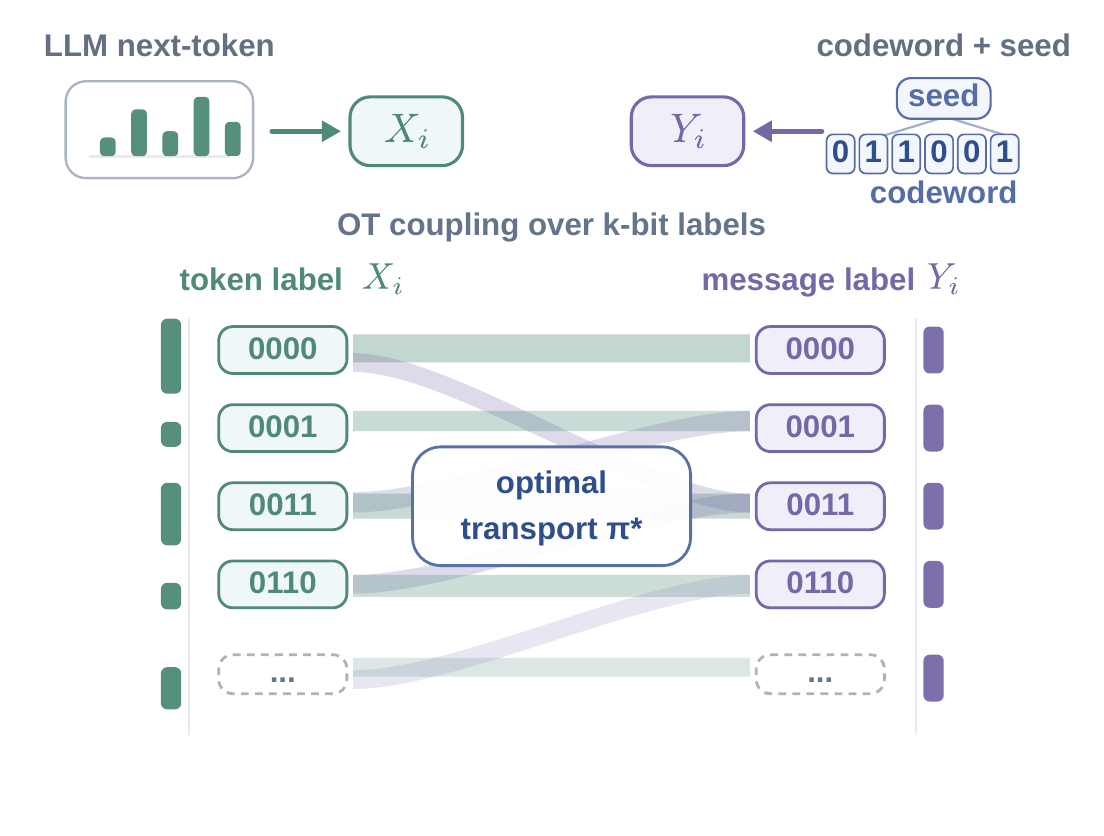}
    \vspace{-8mm}
    \caption{Label-level OT sampling. The optimal coupling matches message label \(Y_i\) to token label \(X_i\) while preserving the LLM-induced marginal \(P_{X_i}\).}
    \label{fig:ot-sampling}
    \vspace{-3mm}
\end{wrapfigure}

At position \(i\), the host next-token distribution \(P_{T_i}\) induces a marginal
over token label \(X_i\),
$
P_{X_i}(x)=\sum_{t:\phi(t)=x}P_{T_i}(t)$,
while the seed and message induce a marginal \(P_{Y_i\mid m}\) over message labels \(Y_i\).
Thus, sampling can be viewed at the label level as matching the message label \(Y_i\)
with \(X_i\).
{By Eq.~\eqref{eq:metric-ot-sequence-loss}, each position
contributes a local Hamming mismatch \(d_H(X_i,Y_i)\) to the decoding metric.
We therefore use \(C(y,x)=d_H(y,x)\) as the Optimal Transport (OT) cost.}

Unbiasedness requires the host
token marginal to be preserved. At the label level, this means that the sampled
\(X_i\) must still have marginal \(P_{X_i}\), while the random mask \(a_{S_i}\) {makes the marginal \(P_{Y_i\mid m}\) of \(Y_i\) uniform}. The remaining design choice is therefore how to
couple these two label distributions so that matched labels are as close as
possible. Formally,
\begin{equation}
\label{eq:design-ot-problem}
\begin{aligned}
\pi^\star
= \arg\min_{\pi}\sum_{y,x}\pi(y,x)d_H(y,x), \,
\text{s.t.} \, \, %
\sum_x \pi(y,x)&=P_{Y_i\mid m}(y), \, \,
\sum_y \pi(y,x)&=P_{X_i}(x).
\end{aligned}
\end{equation}

The above optimization problem is a discrete OT problem~\citep{peyre2019computational}, which is reviewed in Appendix~\ref{app:optimal-transport} and illustrated in Figure~\ref{fig:ot-sampling}. The transport matrix has \(2^k\times 2^k=2^{2k}\) entries; {we use \(k=4\) by default in our experiments, resulting in a \(16\times16\) matrix.} It can be solved via  linear programming~\citep{peyre2019computational} or entropically regularized Sinkhorn iterations~\citep{cuturi2013sinkhorn}.

Given the optimal coupling \(\pi^\star\), the label-level sampling rule and the token distribution are given by:
\begin{equation} \label{eq:design-sampling-rule}
P_{X_i\mid Y_i=y,m}(x) = \frac{\pi^\star(y,x)}{P_{Y_i\mid m}(y)}, \quad
P_{T_i\mid Y_i=y,m}(t) = P_{X_i\mid Y_i=y,m}(\phi(t)) \frac{P_{T_i}(t)}{P_{X_i}(\phi(t))}. \end{equation}

{Algorithm~\ref{alg:unicomark-generation}--Algorithm~\ref{alg:unicomark-extraction} in Appendix~\ref{app:alg} detail  \name{}'s embedding and generation, matched OT sampling, and message recovery.}

\section{Message Accuracy Analysis}
In this section, we rigorously analyze the message accuracy achieved by \name\ in both benign and adversarial settings.
We begin by defining the sampling-induced flip rate and distinguishing tokens that carry watermark information from those that do not. Based on these definitions, we establish Theorem~\ref{thm:main-noisy-recovery}, which bounds the exact-recovery error probability. We then show how this theorem can be used to bound message accuracy in both benign and adversarial settings.

\subsection{Matched Sampling and Label Flip Rate}

With the embedding--extraction rule fixed, the remaining sampling problem is to
reduce the noise between the message label \(Y_i\) and token label \(X_i\) at each position \(i\). From the
decoder's perspective, \(X_i\) is a noisy observation of \(Y_i\). The sampler is
optimized under the constraint that the marginal token distribution remains the
host distribution \(P_{T_i}\).

We summarize the mismatch between \(Y_i\) and \(X_i\) by the per-position
average bit-flip rate \(p_i\). The average \(p\) is taken over the
watermarked tokens; we denote their number by \(A\). After re-indexing these
tokens as \(i=1,\ldots,A\), we write
\vspace{-2mm}
\begin{equation}
p_i=\frac{1}{k}\mathbb{E}_{\pi_i^\star}
\bigl[d_H(Y_i,X_i)\bigr],\qquad
p=\frac{1}{A}\sum_{i=1}^A p_i .
\end{equation}
For a generated text of length \(L\) under no attack, the first \((n-1)\) tokens
do not have a full prefix for seed construction, so \(A=L-(n-1)\).
Here \(\pi_i^\star\) is the matched coupling chosen by the OT sampling rule at
position \(i\). Thus \(p\) is the average routed-bit flip rate induced by the
sampler relative to the embedding target. The OT sampling rule chooses the
coupling between \(Y_i\) and \(X_i\) that minimizes this average mismatch while
preserving the host token marginal.

\subsection{Recovery Bound under Textual Attacks}
\label{subsec:robustness}

The message \(m\) is encoded as the codeword \(c(m)\). During detection,
token labels are unmasked and routed by the seed to codeword coordinates, and the routed bits are aggregated into the relative LLR vector
\(\lambda\), enabling recovery from accumulated evidence on the {codeword}.

Under textual attacks, we use \(A\) to denote the number of watermarked tokens
that are not affected by the attack, and \(B\) to denote the number of tokens
that do not provide the watermark information. Under attack, \(B\) increases
when textual edits introduce tokens or break the original seed-dependent
watermark relation of later tokens.
On the \(A\) tokens, the sampled token label \(X_i\) still follows the original target
message label \(Y_i\), with average bit-flip rate \(p\). On the \(B\) tokens, \(X_i\) no
longer follows the original \(Y_i\); we treat these observations as pure noise,
equivalently with effective flip rate \(1/2\).

The following bound summarizes the resulting exact-recovery guarantee. {For an interpretable analysis, we adopt a simplified model in which the seed-derived routes \(R_{S_i}\) distribute the \(k\) token-label bits uniformly across codeword coordinates, and decoding exactly minimizes the derived metric. {
In practice, deterministic keyed-hash routing and order-2 OSD approximate
these analytical conditions, respectively. Their theory-to-practice
correspondence is evaluated in
Appendix~\ref{app:theory-practice-validation}.}}

\begin{theorem}[Recovery bound under uniform routing]
\label{thm:main-noisy-recovery}
Let \(r\) be the message length and \(N_c\) be the codeword length. For
\(\mathcal C=\{c(m):m\in\{0,1\}^r\}\), define
\(d_{\min}=\min_{m\neq v} d_H(c(m),c(v))\) and
\(\Delta_{\min}=d_{\min}/N_c\). Let \(A\) and \(B\) be the numbers defined
above, and define $L_{\mathrm{eff}}
=
k(1-2p)^2\frac{A^2}{A+B}.$
Under the uniform routing {assumption in
Appendix~\ref{app:recovery-balanced-routing}}, the exact-recovery error probability satisfies
\begin{equation}
\label{eq:analysis-recovery-bound}
\Pr(\hat m_{\mathrm{exact}}\neq m)
\le
(2^r-1)
\exp\left(
-{1}/{2} \cdot \Delta_{\min}L_{\mathrm{eff}}
\right).
\end{equation}
\end{theorem}
The proof is given in Appendix~\ref{app:robustness-analysis}.

{
\emph{Remark:} Equation~\eqref{eq:analysis-recovery-bound} offers a lower bound on the probability that the exact decoder recovers the full message. However, our evaluations show that this bound is loose compared with empirical recovery (e.g., 21.9\% vs. 95.8\%). Additional results are provided in Table~\ref{tab:numerical-recovery-bound} (Appendix~\ref{app:recovery-balanced-routing}). We discuss the factors making this bound conservative in Appendix~\ref{app:loosebound} and leave tightening it to future work.
}

\subsection{Effectiveness and Robustness from Theorem~\ref{thm:main-noisy-recovery}}

{Theorem~\ref{thm:main-noisy-recovery}
provides a
compact characterization of exact recovery.} Here
\(\Pr(\hat m_{\mathrm{exact}}\neq m)\) is the exact-message error probability,
and \(1-\Pr(\hat m_{\mathrm{exact}}\neq m)\) is the corresponding message
accuracy. The payload length \(r\) controls the number of competing messages,
the relative distance \(\Delta_{\min}\) controls codeword separation, and the
aligned/noisy token counts \(A,B\) determine the effective amount of usable
evidence. The sampler affects the bound through \(p\): a smaller flip rate
increases \((1-2p)^2\) and hence \(L_{\mathrm{eff}}\), making the error bound
smaller.

Attacks affect the bound through \(A\) and \(B\):  the  \(A\) tokens
still carry useful information, while the \(B\) tokens introduce
noise. Under the uniform-routing assumption, recovery remains likely when enough
tokens counted by \(A\) survive, equivalently when
\(\Delta_{\min}L_{\mathrm{eff}}\) is large relative to \(r\).

The no-attack case is obtained by taking \(A=L-(n-1)\) and \(B=0\), yielding $L_{\mathrm{eff}}
=
k(1-2p)^2(L-n+1)$,
and the same bound characterizes effectiveness from \(L\) received tokens.

\begin{table*}[t]
\centering
\footnotesize
\caption{Payload sweep at 256 tokens. Message accuracy is reported for
16--64-bit payloads; PPL uses the 32-bit reference in the appendix. The best two results per column are highlighted.
}
\label{tab:main-payload-sweep}
\setlength{\tabcolsep}{3.0pt}
\renewcommand{\arraystretch}{0.85}
\resizebox{\linewidth}{!}{%
\begin{tabular}{@{}llccccc@{\hspace{8pt}}ccccc@{}}
\toprule
\multirow{3}{*}{Model} & \multirow{3}{*}{Method} & \multicolumn{5}{c}{ASAP-essay} & \multicolumn{5}{c}{C4 RealNewsLike} \\
\cmidrule(lr){3-7}\cmidrule(lr){8-12}
& & PPL & \multicolumn{4}{c}{Message accuracy (\%)} & PPL & \multicolumn{4}{c}{Message accuracy (\%)} \\
\cmidrule(lr){4-7}\cmidrule(lr){9-12}
& & & 16 bit & 32 bit & 48 bit & 64 bit & & 16 bit & 32 bit & 48 bit & 64 bit \\
\midrule
\multirow{8}{*}{{Llama-3.1-8B}}
 & No watermark & 9.05 & -- & -- & -- & -- & 8.24 & -- & -- & -- & -- \\
 & MPAC $\delta=1$ & 10.10 & 22.3 & 0.6 & 0.0 & 0.0 & 9.20 & 13.3 & 0.2 & 0.0 & 0.0 \\
 & MPAC $\delta=2$ & 13.80 & 89.1 & 29.7 & 5.1 & 0.3 & 11.62 & 77.9 & 13.7 & 1.8 & 0.0 \\
 & BiMark & 11.99 & 93.0 & 48.4 & 13.7 & 0.5 & 10.58 & 88.7 & 35.0 & 9.0 & 0.0 \\
 & SegMark $\delta=1$ & \bestval{9.85} & 16.8 & 1.2 & 0.0 & 0.0 & \bestval{8.91} & 16.4 & 0.4 & 0.0 & 0.0 \\
 & SegMark $\delta=2$ & 12.92 & 82.4 & 56.5 & 18.0 & 1.2 & 11.22 & 82.4 & 60.2 & 16.4 & 1.9 \\
 & {XMark $\delta=2$} & {9.69} & {67.62} & {15.23} & {2.37} & {0} & {8.67} & {68.46} & {13.92} & {0.91} & {0} \\
 & \name\ $s=0.6$ & \secondbestval{10.10} & \secondbestval{95.9} & \secondbestval{76.8} & \secondbestval{50.1} & \secondbestval{6.8} & \secondbestval{9.20} & \secondbestval{93.8} & \secondbestval{67.0} & \secondbestval{41.0} & \secondbestval{3.9} \\
 & \name\ $s=1.0$ & 11.44 & \bestval{98.4} & \bestval{96.3} & \bestval{94.1} & \bestval{80.7} & 10.10 & \bestval{97.9} & \bestval{94.9} & \bestval{92.4} & \bestval{78.5} \\
\midrule
\multirow{8}{*}{{Gemma-2-9B}}
 & No watermark & 9.49 & -- & -- & -- & -- & 8.64 & -- & -- & -- & -- \\
 & MPAC $\delta=1$ & 10.58 & 20.9 & 0.4 & 0.0 & 0.0 & 9.49 & 18.0 & 0.0 & 0.0 & 0.0 \\
 & MPAC $\delta=2$ & 13.80 & 89.5 & 30.3 & 4.4 & 0.3 & 11.62 & 80.5 & 19.7 & 3.6 & 0.0 \\
 & BiMark & 12.57 & 94.5 & 50.8 & 16.8 & 0.3 & 10.92 & 91.6 & 36.1 & 9.5 & 0.0 \\
 & SegMark $\delta=1$ & \bestval{9.98} & 19.3 & 1.7 & 0.0 & 0.0 & \bestval{9.03} & 17.1 & 0.8 & 0.0 & 0.0 \\
 & SegMark $\delta=2$ & 12.25 & 89.7 & 59.2 & 21.4 & 2.0 & 11.47 & 85.7 & 59.9 & 17.7 & 2.5 \\
 & {XMark $\delta=2$} & {9.98} & {70.11} & {15.62} & {2.67} & {0} & {8.88} & {69.53} & {11.87} & {0.43} & {0} \\
 & \name\ $s=0.6$ & \secondbestval{10.26} & \secondbestval{98.8} & \secondbestval{81.6} & \secondbestval{54.7} & \secondbestval{7.3} & \secondbestval{9.20} & \secondbestval{96.3} & \secondbestval{67.4} & \secondbestval{36.4} & \secondbestval{2.8} \\
 & \name\ $s=1.0$ & 11.27 & \bestval{100.0} & \bestval{98.8} & \bestval{97.6} & \bestval{91.2} & 9.94 & \bestval{100.0} & \bestval{99.0} & \bestval{97.2} & \bestval{80.5} \\
\bottomrule
\end{tabular}
}
\vspace{-2mm}
\end{table*}

\begin{table*}[!t]
\centering
\footnotesize
\caption{Length sweep for a 32-bit payload. PPL and message accuracy are reported at 128, 256, and 512 tokens; the best result per column is highlighted.
We choose $\delta=2$ as it performs the best. %
}
\label{tab:main-length-sweep}
\setlength{\tabcolsep}{2.0pt}
\renewcommand{\arraystretch}{0.85}
\resizebox{\linewidth}{!}{%
\begin{tabular}{@{}llcccccc@{\hspace{8pt}}cccccc@{}}
\toprule
\multirow{3}{*}{Model} & \multirow{3}{*}{Method} & \multicolumn{6}{c}{ASAP-essay} & \multicolumn{6}{c}{C4 RealNewsLike} \\
\cmidrule(lr){3-8}\cmidrule(lr){9-14}
& & \multicolumn{2}{c}{128 tokens} & \multicolumn{2}{c}{256 tokens} & \multicolumn{2}{c}{512 tokens} & \multicolumn{2}{c}{128 tokens} & \multicolumn{2}{c}{256 tokens} & \multicolumn{2}{c}{512 tokens} \\
\cmidrule(lr){3-4}\cmidrule(lr){5-6}\cmidrule(lr){7-8}\cmidrule(lr){9-10}\cmidrule(lr){11-12}\cmidrule(lr){13-14}
& & PPL & Acc. & PPL & Acc. & PPL & Acc. & PPL & Acc. & PPL & Acc. & PPL & Acc. \\
\midrule
\multirow{5}{*}{{Llama-3.1-8B}}
 & MPAC $\delta=2$ & 14.46 & 2.5 & 13.80 & 29.7 & 12.56 & 73.5 & 12.37 & 0.6 & 11.62 & 13.7 & 11.26 & 58.7 \\
 & BiMark & 12.97 & 9.8 & 11.99 & 48.4 & 10.58 & 80.3 & 10.92 & 4.7 & 10.58 & 35.0 & 10.10 & 82.6 \\
 & SegMark $\delta=2$ & 13.47 & 7.4 & 12.92 & 56.5 & 11.71 & 83.3 & 12.18 & 10.5 & 11.22 & 60.2 & 10.57 & 82.7 \\
  & {XMark $\delta=2$} & {10.40} & {1.56} & {9.69} & {15.23} & {8.86} & {53.13} & {9.05} & {1.76} & {8.67} & {13.92} & {8.51} & {53.91} \\
 & \name\ $s=0.6$ & \bestval{10.75} & 24.4 & \bestval{10.10} & 76.8 & \bestval{8.77} & 90.4 & \bestval{9.71} & 13.7 & \bestval{9.20} & 67.0 & \bestval{8.91} & 93.8 \\
 & \name\ $s=1.0$ & 11.99 & \bestval{94.1} & 11.44 & \bestval{96.3} & 10.09 & \bestval{96.8} & 10.58 & \bestval{81.1} & 10.10 & \bestval{94.9} & 9.86 & \bestval{97.6} \\
\midrule
\multirow{5}{*}{{Gemma-2-9B}}
 & MPAC $\delta=2$ & 14.46 & 2.9 & 13.80 & 30.3 & 12.76 & 78.6 & 12.65 & 2.7 & 11.62 & 19.7 & 11.09 & 72.0 \\
 & BiMark & 13.38 & 9.8 & 12.57 & 50.8 & 11.27 & 84.4 & 12.00 & 4.7 & 10.92 & 36.1 & 10.42 & 82.6 \\
 & SegMark $\delta=2$ & 13.17 & 9.8 & 12.25 & 59.2 & 10.98 & 86.7 & 12.11 & 10.7 & 11.47 & 59.9 & 10.58 & 88.9 \\
  & {XMark $\delta=2$} & {10.63} & {2.15} & {9.98} & {15.62} & {9.18} & {55.66} & {9.32} & {0.39} & {8.88} & {11.87} & {8.45} & {48.05} \\
 & \name\ $s=0.6$ & \bestval{11.44} & 26.8 & \bestval{10.26} & 81.6 & \bestval{9.19} & 96.0 & \bestval{9.45} & 13.7 & \bestval{9.20} & 67.4 & \bestval{8.74} & 98.3 \\
 & \name\ $s=1.0$ & 12.18 & \bestval{96.1} & 11.27 & \bestval{98.8} & 10.42 & \bestval{99.2} & 10.42 & \bestval{85.9} & 9.94 & \bestval{99.0} & 9.49 & \bestval{100.0} \\
\bottomrule
\end{tabular}
}
\vspace{-4mm}
\end{table*}

\section{Experiments}
\vspace{-2mm}
\noindent\textbf{Setup.}
We evaluate watermarking performance on %
Gemma-2-9B~\citep{team2024gemma}
and Llama-3.1-8B~\citep{grattafiori2024llama}. Generation prefixes are drawn
from ASAP-essay~\citep{shermis2014state} and a random subset of C4
RealNewsLike~\citep{raffel2020exploring}. Generated continuations contain 128--512 token length. We use \emph{message accuracy} to measure
exact recovery: the fraction of samples whose decoded message 100\% match the embedded message.
Perplexity (PPL) is to measure text quality.

We compare {\name} with MPAC~\citep{yoo2023robust},
SegMark~\citep{qu2025provably}, BiMark~\citep{feng2025bimark}, { and XMark~\citep{xu2026xmark}}. In MPAC, SegMark, { and XMark}, $\delta$
controls the sampling-bias strength.
In \name, the trade-off sweep varies $s$ in
$P_s=(1-s)P_T+sP_{\mathrm{OT}}$, where $s=0$ gives ordinary LLM sampling and
$s=1$ gives the full OT sampler.

For downstream evaluation, we follow prior works~\citep{feng2025bimark,chen2025improved} and evaluate summarization
on CNN/DailyMail~\citep{see2017get} using task-specialized
\texttt{bart-large-cnn}~\citep{lewis2020bart}, and translation on WMT16
En$\rightarrow$Cs~\citep{bojar2016findings} using
\texttt{mbart-large-50-many-to-many-mmt}~\citep{tang2020multilingual}. { The primary goal is to verify that unbiased sampling preserves generation quality in downstream tasks. Note that these task-specialized models typically produce short, low-entropy outputs, providing limited watermark evidence for reliable recovery of longer messages. Therefore, we focus on evaluating generation quality preservation in these downstream tasks.}
{\bf More settings and results
are in Appendix \ref{app:experimental-details}.}

\vspace{-2mm}
\subsection{Results Under no Attack}
\vspace{-2mm}

\noindent\textbf{Recovery under no attack.}
Table~\ref{tab:main-payload-sweep} shows that \name\ gives the strongest message accuracy across both models and prompt sources while keeping PPL competitive. At
32 bits, \name\ %
reaches 94.9--99.0\% accuracy; at 64 bits,
\name\ with $s=1.0$ still reaches 78.5--91.2\%.

Table~\ref{tab:main-length-sweep} shows the same trend under shorter {decoding
lengths}. For 32-bit payloads, \name\ with $s=1.0$ reaches 81.1--96.1\%
accuracy at 128 tokens and 96.8--100.0\% at 512 tokens. Overall, \name\ remains
reliable at 32 and 48 bits, remains usable at 64 bits, and reaches high accuracy
with shorter {decoding lengths}. Appendix~\ref{app:full-payload-length-sweeps} reports the full
message-length $\times$ {decoding-length} sweeps for both message accuracy and
bit accuracy.

\begin{figure}[t]
    \centering
    \vspace{-2mm}
    \begin{subfigure}[t]{0.49\linewidth}
        \centering
        \includegraphics[width=\linewidth]{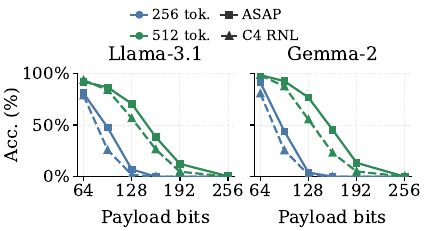}
        \caption{\textbf{Payload capacity under fixed {decoding lengths}.}
        Message accuracy as a function of payload length for \name\ at $s=1$.
        }
        \label{fig:payload-capacity}
    \end{subfigure}
    \hfill
    \begin{subfigure}[t]{0.49\linewidth}
        \centering
        \includegraphics[width=\linewidth]{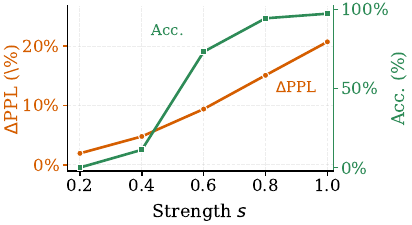}
        \caption{\textbf{Strength--quality trade-off.}
        {Message accuracy and relative PPL vs. $s$
        (Llama-3.1-8B, C4 RealNewsLike; 32-bit payload; 256 tokens).}}
        \label{fig:clean-tradeoff}
    \end{subfigure}
    \vspace{-2mm}
    \caption{\textbf{Recovery under no attacks and quality trade-offs.}
    Left: payload scaling under fixed {decoding lengths}. Right: recovery--quality
    trade-off as watermark strength increases.}
    \label{fig:main-clean-results}
   \vspace{-2mm}
\end{figure}

Figure~\ref{fig:payload-capacity} visualizes message accuracy vs. payload size: accuracy remains high when payload is up to one quarter of the {decoding length}, and decreases approximately linearly as the size increases.

\begin{table}[!t]
\centering
\caption{Downstream task quality ({ mean $\pm$ standard deviation on 512 samples}) and 4-bit message recovery results.
Summarization with BART-large-CNN and Translation with mBART-large-50.
}
\label{tab:downstream-main}
\footnotesize
\setlength{\tabcolsep}{2pt}
\renewcommand{\arraystretch}{0.95}
\begin{tabular*}{\linewidth}{@{\extracolsep{\fill}}lrrrrrr@{}}
\toprule
& \multicolumn{3}{c}{\textbf{CNN/DailyMail Summarization}} & \multicolumn{3}{c}{\textbf{WMT16 En$\rightarrow$Cs Translation}} \\
\cmidrule(lr){2-4}\cmidrule(lr){5-7}
Method & \shortstack{ROUGE-1\\F1 (\%)} & \shortstack{BERTScore\\F1 (\%)} & \shortstack{Recovery\\(\%)} & \shortstack{Sentence\\BLEU} & \shortstack{Corpus\\BLEU} & \shortstack{Recovery\\(\%)} \\
\midrule
No watermark & 38.9 $\pm$ 12.7 & 87.6 $\pm$ 2.3 & --- & 16.1008 $\pm$ 14.9396 & 15.5255 & --- \\
MPAC $\delta=1$ & 38.1 $\pm$ 11.8 & 87.4 $\pm$ 2.1 & {33.40} & 14.6532 $\pm$ 12.9139 & 14.0274 & {25.78} \\
MPAC $\delta=2$ & 36.7 $\pm$ 11.1 & 87.1 $\pm$ 2.0 & {69.14} & 11.9092 $\pm$ 11.4164 & 10.9240 & {52.15} \\
BiMark & 37.5 $\pm$ 11.0 & 87.3 $\pm$ 2.0 & {74.80} & 13.8294 $\pm$ 12.5706 & 13.1443 & {58.20} \\
SegMark $\delta=1$ & 38.3 $\pm$ 11.7 & 87.1 $\pm$ 2.1 & {21.68} & 14.8932 $\pm$ 13.9812 & 13.9174 & {15.62} \\
SegMark $\delta=2$ & 36.0 $\pm$ 11.2 & 87.4 $\pm$ 2.3 & {56.64} & 12.0072 $\pm$ 12.1942 & 11.1735 & {42.38} \\
{XMark $\delta=2$} & {36.8 $\pm$ 11.1} & {87.1 $\pm$ 2.1} & {67.77} & {13.2102 $\pm$ 13.5243} & {11.3421} & {50.00} \\
\name\ $s=0.6$ & 37.9 $\pm$ 11.6 & 87.4 $\pm$ 2.2 & {58.79} & 16.0943 $\pm$ 14.4106 & 15.4893 & {47.46} \\
\name\ $s=0.8$ & 38.8 $\pm$ 11.9 & 87.5 $\pm$ 2.2 & {73.83} & 16.1448 $\pm$ 14.4899 & 15.4651 & {60.16} \\
\name\ $s=1.0$ & 38.0 $\pm$ 11.5 & 87.4 $\pm$ 2.1 & {82.81} & 14.6087 $\pm$ 13.3300 & 14.2696 & {69.14} \\

\bottomrule
\end{tabular*}
\vspace{-4mm}
\end{table}

\begingroup

\noindent
\begin{minipage}[t]{0.6\textwidth}
\vspace{-3mm}
\textbf{False attribution.}
Table~\ref{tab:false-attribution} shows the results on Llama-3.1-8B and C4.
Using the minimum normalized decoding metric with a threshold calibrated at
FPR=1\%, the detector identifies 97.6\% of watermarked outputs.
Overall, 93.2\% of the watermarked outputs are both identified and decoded
correctly.
\end{minipage}
\hfill
\begin{minipage}[t]{0.36\textwidth}
\vspace{-3mm}
\centering
\footnotesize
\renewcommand{\arraystretch}{0.88}
\setlength{\tabcolsep}{3pt}
\captionsetup{hypcap=false}
\captionof{table}{False attribution at 1\% FPR.}
\vspace{-2mm}
\label{tab:false-attribution}
\begin{tabular}{@{}lr@{}}
\toprule
\textbf{Metric} & \textbf{Rate} \\
\midrule
Watermark detected & 97.6\% \\
Detected and decoded correctly & 93.2\% \\
\bottomrule
\end{tabular}
\end{minipage}
\endgroup

\noindent\textbf{Recovery--quality trade-off.}
Figure~\ref{fig:clean-tradeoff} shows that increasing $s$ improves  recovery but raises relative PPL, revealing a trade-off between recovery and generation quality under unbiased sampling.

\noindent\textbf{Downstream task.}
Table~\ref{tab:downstream-main} shows that \name\ achieves task quality close to the no-watermark baseline.  %
On CNN/DailyMail summarization,
\name\ with $s=0.8$ gives ROUGE-1 38.8 and BERTScore 87.5, compared with 38.9
and 87.6 without watermarking. On WMT16 En$\rightarrow$Cs translation,
\name\ with $s=0.6$/$s=0.8$ gives BLEU 15.4893/15.4651, compared with 15.5255
without watermarking. Overall, \name\ maintains competitive downstream quality.
{ Further, \name\ exactly recovers 82.8\% and 69.1\% of the 4-bit messages on the two datasets.}

{
\begin{table}[!t]
\captionsetup{type=table,skip=4pt}
\centering
\footnotesize
\setlength{\tabcolsep}{2pt}
\caption{Message accuracy (\%) for 32-bit payloads at 256 tokens on
ASAP Essay and C4 RealNewsLike, by model, sampler, routing, and recovery method. Con: Concentrated; Uni: Uniform.}
\label{tab:main-co-design-ablation}
\begin{tabular*}{\linewidth}{@{\extracolsep{\fill}}llrrrrrr@{}}
\toprule
& & \multicolumn{4}{c}{No ECC} & \multicolumn{2}{c}{ECC + OSD} \\
\cmidrule(lr){3-6}\cmidrule(lr){7-8}
Model & Dataset
& \shortstack{BiMark-Con} & \shortstack{BiMark-Uni}
& \shortstack{OT-Con} & \shortstack{OT-Uni}
& \shortstack{BiMark-Uni} & \shortstack{OT(full)-Uni} \\
\midrule
Llama-3.1-8B & ASAP & 48.44 & 72.46 & 65.23 & 78.91 & 90.23 & \textbf{96.29} \\
Llama-3.1-8B & C4   & 34.96 & 63.87 & 46.68 & 67.77 & 83.20 & \textbf{94.92} \\
\addlinespace[2pt]
Gemma-2-9B   & ASAP & 50.78 & 69.92 & 60.94 & 83.98 & 93.55 & \textbf{98.83} \\
Gemma-2-9B   & C4   & 36.13 & 60.16 & 45.90 & 71.68 & 83.01 & \textbf{99.02} \\
\bottomrule
\end{tabular*}
\vspace{-2mm}
\end{table}
}

\textbf{Ablation study.}
Table~\ref{tab:main-co-design-ablation} shows the results.
The BiMark-based
control combines BiMark sampling, concentrated per-token routing, and
uncoded voting; full \name\ combines OT sampling, uniform routing, and ECC
with relative-LLR aggregation and order-2 OSD.
{With uncoded voting, uniform routing gives higher message accuracy than concentrated routing for both BiMark and OT sampling in all four model--dataset combinations.}
With uniform routing and coded recovery fixed, OT sampling improves over
BiMark sampling in all four settings. Under uniform OT routing, adding
ECC and its decoder improves message accuracy by 14.85--27.34 percentage
points. The full \name\ construction recovers 94.92--99.02\% of messages
across the four model--dataset combinations.

\begin{figure}[!t]%
    \centering
    \begin{minipage}[t]{0.49\linewidth}
        \centering
        \includegraphics[width=\linewidth]{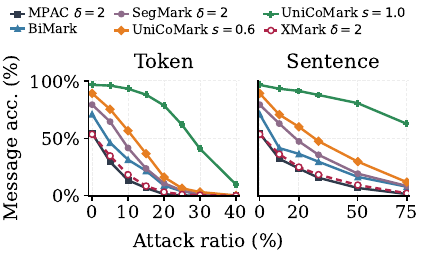}
        \vspace{-1.5mm}

        {\footnotesize (a) Llama-3.1-8B mixed edit robustness.\par}
    \end{minipage}
    \hfill
    \begin{minipage}[t]{0.49\linewidth}
        \centering
        \includegraphics[width=\linewidth]{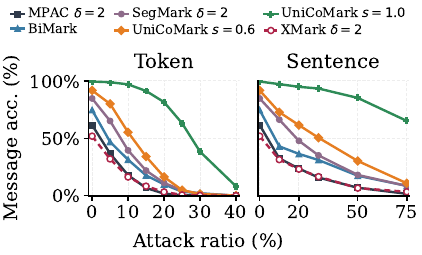}
        \vspace{-1.5mm}

        {\footnotesize (b) Gemma-2-9B mixed edit attacks.\par}
    \end{minipage}
    \captionsetup{type=figure,hypcap=false}
    \caption{{Robustness under mixed edit attacks
(32-bit payload; 512-token generations).}}
    \label{fig:main-attacks}
    \label{fig:llama-attacks}
    \label{fig:gemma-attacks}
    \vspace{-2mm}
\end{figure}
\par %

\begin{table}[!t]
\centering
\caption{{Robustness under DIPPER attack
(32-bit payload; 512-token generations; message acc, \%).}}
\label{tab:paraphrase-both}
\footnotesize
\setlength{\tabcolsep}{1.2pt}
\renewcommand{\arraystretch}{1.0}
\begin{tabular*}{\linewidth}{@{\extracolsep{\fill}}l*{6}{r}@{\hspace{6pt}}*{6}{r}@{}}
\toprule
& \multicolumn{6}{c}{\textbf{Llama-3.1-8B}} & \multicolumn{6}{c}{\textbf{Gemma-2-9B}} \\
\cmidrule(lr){2-7}\cmidrule(lr){8-13}
Method & \scriptsize Orig. & \scriptsize l20/o0 & \scriptsize l20/o20 & \scriptsize l40/o0 & \scriptsize l40/o40 & \scriptsize l80/o80 & \scriptsize Orig. & \scriptsize l20/o0 & \scriptsize l20/o20 & \scriptsize l40/o0 & \scriptsize l40/o40 & \scriptsize l80/o80 \\
\midrule
MPAC $\delta=2$ & 54.4 & 0.3 & 0.6 & 0.0 & 0.0 & 0.0 & 61.5 & 0.4 & 0.0 & 0.0 & 0.0 & 0.0 \\
BiMark & 71.0 & 0.9 & 1.0 & 0.0 & 0.0 & 0.0 & 74.6 & 1.6 & 0.0 & 0.0 & 0.0 & 0.0 \\
SegMark $\delta=2$ & 79.3 & 1.4 & 1.2 & 0.0 & 0.0 & 0.0 & 84.7 & 1.7 & 0.0 & 0.0 & 0.0 & 0.0 \\
{XMark $\delta=2$} & {55.3} & {0.8} & {1.0} & {0.0} & {0.0} & {0.0} & {50.4} & {1.2} & {1.0} & {0.0} & {0.0} & {0.0} \\
\name\ $s=0.6$ & 89.2 & 3.4 & 2.7 & 0.4 & 0.2 & 0.0 & 91.7 & 1.6 & 0.0 & 0.0 & 0.0 & 0.0 \\
\name\ $s=1.0$ & \bestval{96.5} & \bestval{35.3} & \bestval{33.0} & \bestval{3.1} & \bestval{1.0} & 0.0 & \bestval{99.4} & \bestval{26.1} & \bestval{1.2} & 0.0 & 0.0 & 0.0 \\
\bottomrule
\end{tabular*}
\vspace{-4mm}
\end{table}

\subsection{Robustness Under Attack}

    Mixed edit attacks select insertion, deletion,
    or replacement by a pseudorandom seed for each attacked unit. For
    paraphrase robustness, we use DIPPER~\citep{krishna2023paraphrasing}. In
    DIPPER, $lXoY$ denotes lexical diversity $X$ and order diversity $Y$; larger
    values indicate stronger paraphrasing.

Figure~\ref{fig:llama-attacks} shows that \name\ is more robust under token- and
sentence-level edits. At 15\% token-level mixed edits and 30\% sentence-level mixed edits,
\name\ with $s=1.0$ keeps about 88\% accuracy. This matches the robustness
analysis in \cref{subsec:robustness}: local edits remove or corrupt
detector-visible observations, while {relative LLRs aggregate the remaining evidence for recovery}.

Table~\ref{tab:paraphrase-both} shows  DIPPER~\citep{krishna2023paraphrasing} is a much stronger attack than  textual editing.
All {tested baselines} are ineffective under paraphrasing, but \name\ remains the
strongest  under mild and medium settings, especially at $s=1.0$. For
$l20o0$/$l20o20$, \name\ reaches 35.3\%/33.0\% accuracy. Stronger paraphrasing, e.g., $l40o40$ largely defeats all methods. This is the main remaining limitation:
{strong paraphrasing} can replace or reorder the local evidence used by the
detector.

\vspace{-2mm}
\subsection{Additional Results}\label{sec:additional-results}
\vspace{-2mm}

{
{\bf OSD recovery vs. exact recovery.}
Table~\ref{tab:osd16-recovery-boundary} in
Appendix~\ref{app:osd-llr} compares OSD-2 with exact decoding.
The recovery gap is at most 0.1\%, and OSD-2 achieves the
optimal decoding objective in at least 99.56\% of cases
across all evaluated watermark strengths.
Notably, exact decoding becomes computationally
intractable for payloads exceeding 24 bits.
}
\vspace{-1mm}

{
{\bf Recovery lower bound.} We evaluate the recovery lower bound established in
Theorem~\ref{thm:main-noisy-recovery} using the measured $p$, $A$, and $B$ for each text.
As shown in Table~\ref{tab:numerical-recovery-bound} in Appendix~\ref{app:recovery-balanced-routing}, the resulting
lower bound is approximately 20\% for both evaluated models
under 5\% token-level mixed edits.
We further discuss factors contributing to the looseness
of the bound and leave its tightening for future work.
}
\vspace{-1mm}

{
{\bf Generation overhead.}
Table~\ref{tab:generation-overhead-detailed} in Appendix~\ref{app:generation-overhead} reports the wall-clock time
required to generate 128 tokens per prompt.
The generation overhead is below 9\% across all evaluated settings.
}
\vspace{-1mm}

\captionsetup{skip=10pt}
\setlength{\textfloatsep}{20pt plus 2pt minus 4pt}
\setlength{\dbltextfloatsep}{20pt plus 2pt minus 4pt}

\vspace{-2mm}
\section{Related Work}
\label{sec:related}
\vspace{-2mm}

\noindent {\bf Zero-bit and unbiased watermarking.}
Zero-bit methods embed and detect a keyed signal, with follow-up work improving power, robustness, and deployability~\citep{kirchenbauer2023watermark, zhao2023provable, dathathri2024scalable}. Unbiased methods preserve the host distribution through Gumbel sampling, reweighting, coupling, or optimal transport~\citep{hu2023unbiased, wu2023resilient, chen2025improved, tsur2025heavywater}; they motivate our marginal constraint but not robust exact multi-bit recovery.
\vspace{-5mm}

\noindent {\bf Multi-bit watermarking.}
MPAC assigns tokens to message positions~\citep{yoo2023robust}, SegMark uses pseudo-random segments and robust aggregation~\citep{qu2025provably}, and BiMark extends unbiased reweighting~\citep{feng2025bimark}; Table~\ref{tab:intro-method-heatmap} compares them. { XMark~\citep{xu2026xmark} extends MPAC with a newly designed leave-one-shard-out green-list encoding and constrained token–shard mapping to improve text quality and bit recovery from short generated outputs.}
We omit the code-unavailable StealthInk~\citep{jiang2025stealthink}, whose reported bit accuracy (Table 4) is below MPAC and SegMark.
\vspace{-1mm}

\noindent {
ArcMark~\citep{gilani2026arcmark} is the most closely related work to
{\name}, as both employ OT for unbiased watermark
sampling. However, they differ substantially in their objectives and designs.
\emph{Objective:}
ArcMark focuses on distortion-free channel capacity and rate analysis,
whereas {\name} jointly targets unbiased sampling and robust message
recovery under textual edits. These distinct objectives motivate
different choices in codeword construction, evidence aggregation,
and decoding.
\emph{Method and robustness:}
ArcMark combines random linear coding, circular symbol representations,
and angular-cost OT embedding. In contrast, {\name} co-designs
embedding and extraction around a fixed codeword, from which we
derive a recovery-oriented sampling cost and marginal-preserving OT
formulation. This design enables finite-length robustness analysis
and extensive evaluation against token- and sentence-level insertions,
deletions, replacements, and paraphrasing.
\emph{Decoding scalability:}
ArcMark exhaustively enumerates candidate messages, resulting in
exponential complexity in payload length. In contrast, {\name}
aggregates observations into a fixed-length reliability vector
and employs second-order OSD, which
reduces the candidate search space to quadratic growth
in payload length and enabling more scalable message recovery.
}

\noindent {\bf Orthogonal directions.}
These include cryptographically verifiable watermarks~\citep{christ2024undetectable, christ2024pseudorandom,cohen2025watermarking}; in-context, semantic, or sentence-level watermarking~\citep{liu2025context, lu2024entropy, liu2023semantic, huo2025pmark, liu2024adaptive, hou2024semstamp, munyer2024deeptextmark}; and studies of paraphrasing, stealing, spoofing, and benchmark-based evaluation~\citep{giboulot2024watermax, jovanovic2024watermark, tu2024waterbench, piet2025markmywords,pang2024attacking, omidi2026google,omidi2026unified}.

\vspace{-2mm}
\section{Conclusion}
\vspace{-2mm}
\looseness=-1
We present {\name}, an unbiased and robust multi-bit LLM watermarking method
that co-designs code-based embedding--extraction with unbiased OT sampling. Our analysis gives an exact-recovery guarantee under sampling noise and textual attacks. Experiments show robust recovery in clean and adversarial settings, outperforming strong baselines while preserving text quality.

\section*{AI Use Statement}
Generative AI tools were used to assist with language editing, manuscript
restructuring, and summarizing author-provided experimental results in the
appendix. The authors reviewed the AI-assisted text and numerical statements
against their research records and take responsibility for the final content,
claims, and artifacts in this work.

\subsubsection*{Acknowledgments}
We thank the anonymous reviewers for their valuable and constructive feedback.
This work was supported in part by the National Science Foundation (NSF)
under Grant Nos. ECCS-2216926, CCF-2331302, CNS-2241713, and CNS-2339686.

\bibliography{final/references}
\bibliographystyle{iclr2027_conference}

\clearpage
\appendix
\raggedbottom

\section{Algorithms}\label{app:alg}

\begingroup
\setlength{\intextsep}{4pt}
\begin{algorithm}[H]
\footnotesize
\caption{\name\ embedding and generation}
\label{alg:unicomark-generation}
\begin{algorithmic}[1]
\Input Payload $m\in\{0,1\}^r$, prompt, secret key, generator matrix
$G\in\mathbb F_2^{r\times N_c}$, token-label map
$\phi:V\to\{0,1\}^k$, generation length $L$, strength $s\in[0,1]$.
\Output Watermarked token sequence $\wh t_{1:L}$.
\State $c(m)\gets mG \pmod 2$
\For{$i=1,\ldots,L$}
    \State Obtain the host next-token distribution
    $P_{T_i}(\cdot)=\Pr(T_i=\cdot\mid \mathrm{prompt},\wh t_{1:i-1})$.
    \If{$i<n$}
        \State Sample $\wh t_i\sim P_{T_i}$.
    \Else
        \State Compute the seed
        $s_i\gets F_{\mathrm{key}}(\wh t_{i-n+1},\ldots,\wh t_{i-1})$.
        \State $\wh t_i\gets
        \Call{MatchedOTSampling}{P_{T_i},s_i,c(m),\phi,s}$.
    \EndIf
\EndFor
\State \Return $\wh t_{1:L}$.
\end{algorithmic}
\end{algorithm}

\begin{algorithm}[H]
\footnotesize
\caption{\textsc{MatchedOTSampling}: matched OT sampling}
\label{alg:matched-ot-sampling}
\begin{algorithmic}[1]
\Input Host distribution $P_T\in\Delta(V)$, seed $s_i$, codeword
$c(m)\in\{0,1\}^{N_c}$, token-label map $\phi:V\to\{0,1\}^k$,
strength $s\in[0,1]$.
\Output Sampled token $t_i$.
\State Derive the route
$R_{s_i}=(j_{i,1},\ldots,j_{i,k})\in[N_c]^k$ and mask
$a_{s_i}\in\{0,1\}^k$ from $s_i$.
\State Form the message label
$y_i\gets (c(m)_{j_{i,1}},\ldots,c(m)_{j_{i,k}})\oplus a_{s_i}$.
\ForAll{$x\in\{0,1\}^k$}
    \State $P_X(x)\gets \sum_{t:\phi(t)=x}P_T(t)$. %
    \State
    $P_Y(x)\gets 2^{-k}$.
\EndFor
\State Solve the label-level optimal transport problem
$
\pi^\star
=\argmin_{\pi\in\Pi(P_Y,P_X)}
\sum_{y,x\in\{0,1\}^k}\pi(y,x)d_H(y,x).
$
\ForAll{$x\in\{0,1\}^k$}
    \State $P_{X\mid Y=y_i}(x)\gets \pi^\star(y_i,x)/P_Y(y_i)$.
\EndFor
\ForAll{$t\in\operatorname{supp}(P_T)$}
    \State $P_{\mathrm{OT}}(t)\gets
    P_{X\mid Y=y_i}(\phi(t))P_T(t)/P_X(\phi(t))$.
\EndFor
\State $P_s\gets (1-s)P_T+sP_{\mathrm{OT}}$.
\State Sample $t_i\sim P_s$.
\State \Return $t_i$.
\end{algorithmic}
\end{algorithm}

\begin{algorithm}[H]
\footnotesize
\caption{\name\ extraction and message recovery}
\label{alg:unicomark-extraction}
\begin{algorithmic}[1]
\Input Observed token sequence $\wt t_{1:L}$, secret key, token-label map
$\phi:V\to\{0,1\}^k$, generator matrix $G\in\mathbb F_2^{r\times N_c}$.
\Output Recovered watermark message $\wh m$.
\For{$\ell=1,\ldots,N_c$}
    \State $N_\ell(0)\gets 0$, $N_\ell(1)\gets 0$.
\EndFor
\For{$i=n,\ldots,L$}
    \State Recompute the seed
    $s_i\gets F_{\mathrm{key}}(\wt t_{i-n+1},\ldots,\wt t_{i-1})$.
    \State Derive the route
    $R_{s_i}=(j_{i,1},\ldots,j_{i,k})$ and mask $a_{s_i}$ from $s_i$.
    \State Extract the unmasked token label
    $z_i\gets \phi(\wt t_i)\oplus a_{s_i}$.
    \For{$q=1,\ldots,k$}
        \State $\ell\gets j_{i,q}$.
        \State $N_\ell(z_{i,q})\gets N_\ell(z_{i,q})+1$.
    \EndFor
\EndFor
\For{$\ell=1,\ldots,N_c$}
    \State $\lambda_\ell\gets N_\ell(1)-N_\ell(0)$.
\EndFor
\State Recover the payload by OSD:
$\wh m\gets \mathrm{OSD}(\lambda,G)$.
\State \Return $\wh m$.
\end{algorithmic}
\end{algorithm}
\endgroup

\section{Relative LLR aggregation and OSD Decoding}
\label{app:osd-llr}

For a seed \(s_i\), let \(R_{s_i}=(j_{i,1},\ldots,j_{i,k})\in[N_c]^k\)
be the route into outer-code coordinates, and let \(a_{s_i}\in\{0,1\}^k\) be
the mask.  For token \(t_i\), define the unmasked token label
\begin{equation}
\label{eq:osd-unmasked-label}
z_i=\phi(t_i)\oplus a_{s_i}.
\end{equation}
Thus each component \(z_{i,q}\), together with its route \(j_{i,q}\), is a
routed bit assigned to an outer-code coordinate.  For coordinate index
\(\ell\in[N_c]\) and bit \(b\in\{0,1\}\), define the number of routed bits with
value \(b\) at coordinate \(\ell\):
\begin{equation}
\label{eq:osd-coordinate-counts}
N_\ell(b)
=
\sum_{i=n}^L\sum_{q=1}^k
\mathbf 1\{j_{i,q}=\ell,\ z_{i,q}=b\}.
\end{equation}
The relative LLR, hard decision, and reliability are
\begin{equation}
\label{eq:osd-relative-llr}
\lambda_\ell=N_\ell(1)-N_\ell(0),
\qquad
\hat y_\ell=\mathbf 1\{\lambda_\ell{>}0\},
\qquad
\rho_\ell=|\lambda_\ell|.
\end{equation}
When \(\lambda_\ell=0\), the hard decision is arbitrary because
\(\rho_\ell=0\).

\begin{lemma}[Additive relative LLR under a binary symmetric channel (BSC) abstraction]
\label{lem:osd-bsc-llr}
Fix a codeword coordinate index \(\ell\), and let
\begin{equation}
\label{eq:osd-routed-bit-set}
\mathcal O_\ell=\{(i,q):j_{i,q}=\ell\},
\qquad
\mathcal Z_\ell=\{z_{i,q}:(i,q)\in\mathcal O_\ell\}.
\end{equation}
Conditioned on the true codeword bit \(c_\ell\), suppose the routed bits in
\(\mathcal Z_\ell\) are independent and pass through the same BSC\((p)\):
\begin{equation}
\label{eq:osd-bsc-model}
\Pr(z=c_\ell)=1-p,
\qquad
\Pr(z\neq c_\ell)=p,
\qquad
0<p<\frac12.
\end{equation}
Then the coordinate-level log-likelihood ratio is
\begin{equation}
\label{eq:osd-bsc-llr-one-zero}
\log
\frac{\Pr(\mathcal Z_\ell\mid c_\ell=1)}
{\Pr(\mathcal Z_\ell\mid c_\ell=0)}
=
\bigl(N_\ell(1)-N_\ell(0)\bigr)
\log\frac{1-p}{p}.
\end{equation}
Equivalently,
\begin{equation}
\label{eq:osd-bsc-llr-zero-one}
\log
\frac{\Pr(\mathcal Z_\ell\mid c_\ell=0)}
{\Pr(\mathcal Z_\ell\mid c_\ell=1)}
=
\bigl(N_\ell(1)-N_\ell(0)\bigr)
\log\frac{p}{1-p}.
\end{equation}
Thus \(\lambda_\ell=N_\ell(1)-N_\ell(0)\) is a positive rescaling of the
\(1\)-versus-\(0\) LLR in Eq.~\eqref{eq:osd-bsc-llr-one-zero}; its sign gives
the hard decision and \(|\lambda_\ell|\) gives the reliability.
\end{lemma}

\begin{proof}
Under Eq.~\eqref{eq:osd-bsc-model},
\[
\Pr(\mathcal Z_\ell\mid c_\ell=0)
=
(1-p)^{N_\ell(0)}p^{N_\ell(1)}
\qquad\text{and}\qquad
\Pr(\mathcal Z_\ell\mid c_\ell=1)
=
p^{N_\ell(0)}(1-p)^{N_\ell(1)}.
\]
Taking the log ratio gives Eq.~\eqref{eq:osd-bsc-llr-one-zero}; reversing the
ratio gives Eq.~\eqref{eq:osd-bsc-llr-zero-one}.
\end{proof}

The vector \(\lambda=(\lambda_1,\ldots,\lambda_{N_c})\) is used as the soft
input to the outer code.  With hard decisions \(\hat y_\ell\) and reliabilities
\(\rho_\ell\), the corresponding soft-decision decoding objective is the
weighted nearest-codeword problem
\begin{equation}
\label{eq:osd-weighted-objective}
\min_{m\in\{0,1\}^r}
\sum_{\ell=1}^{N_c}
\rho_\ell
\mathbf 1\{c_\ell(m)\neq \hat y_\ell\}.
\end{equation}
\begingroup
We use ordered statistics decoding (OSD)~\citep{fossorier1995soft} to
approximately minimize Eq.~\eqref{eq:osd-weighted-objective}.

Let \(G\in\mathbb F_2^{r\times N_c}\) be the generator matrix. We first scan
coordinates in decreasing order of reliability \(\rho_\ell\) and select \(r\)
linearly independent columns of \(G\). We place these columns first and apply
the same reordering to the hard decisions. Let \(\sigma\) denote the resulting
coordinate order and \(\Pi_\sigma\) its permutation matrix. The permuted inputs are
\begin{equation}
\label{eq:osd-permuted-inputs}
\hat y^\sigma=(\hat y_{\sigma(1)},\ldots,\hat y_{\sigma(N_c)}),
\qquad
G^\sigma=G\Pi_\sigma.
\end{equation}
Since the first \(r\) columns are linearly independent, Gaussian elimination
transforms \(G^\sigma\) into systematic form:
\begin{equation}
\label{eq:osd-systematic-form}
\widetilde G^\sigma=[I_r\ P].
\end{equation}
The hard decisions at these selected positions are
\begin{equation}
\label{eq:osd-hard-information}
\hat b=(\hat y^\sigma_1,\ldots,\hat y^\sigma_r).
\end{equation}

Order-\(p_{\mathrm{OSD}}\) OSD tests changes to at most \(p_{\mathrm{OSD}}\)
of these bits. It enumerates the patterns
\begin{equation}
\label{eq:osd-test-patterns}
e\in\{0,1\}^r,
\qquad
\operatorname{wt}_H(e)\le p_{\mathrm{OSD}}.
\end{equation}
For each pattern, we change the selected bits and re-encode them to obtain a
candidate codeword, then restore the original coordinate order:
\begin{equation}
\label{eq:osd-candidate-codeword}
b^{(e)}=\hat b\oplus e,
\qquad
c^{(e),\sigma}=b^{(e)}\widetilde G^\sigma,
\qquad
c^{(e)}=c^{(e),\sigma}\Pi_\sigma^{-1}.
\end{equation}
Each candidate is scored by the weighted mismatch in
Eq.~\eqref{eq:osd-weighted-objective}:
\begin{equation}
\label{eq:osd-candidate-score}
D_{\mathrm{OSD}}^{(e)}
=
\sum_{\ell=1}^{N_c}\rho_\ell
\mathbf 1\{c_\ell^{(e)}\neq\hat y_\ell\}.
\end{equation}
We select the codeword with the smallest score and recover its corresponding
message. The number of candidates is
\begin{equation}
\label{eq:osd-candidate-count}
\sum_{j=0}^{p_{\mathrm{OSD}}}\binom{r}{j}.
\end{equation}
We use \(p_{\mathrm{OSD}}=2\) by default.
\endgroup

\begingroup
\paragraph{OSD approximation check.}
{OSD searches only its generated candidates, whereas exact
decoding searches all valid codewords.}

We perform a small exact-enumeration check at 16- and 24-bit payloads, where
exhaustive maximum-likelihood decoding remains feasible. As shown in
Table~\ref{tab:osd-exact-check}, OSD-2, OSD-3, and exact decoding recover the
message in all evaluated cases at both payload sizes.

\begin{table}[H]
\centering
\setlength{\tabcolsep}{5pt}
\caption{Exact-enumeration check for OSD. Results are message accuracy (\%).}
\label{tab:osd-exact-check}
\begin{tabular}{rrrr}
\toprule
Payload & OSD-2 & OSD-3 & Exact ML \\
\midrule
16 bits & 100.00 & 100.00 & 100.00 \\
24 bits & 100.00 & 100.00 & 100.00 \\
\bottomrule
\end{tabular}
\end{table}
\endgroup

\begingroup
We further compare OSD-2 with exact ML for 16-bit messages decoded from 64 tokens,
using the same extracted observations from Llama-3.1-8B and Gemma-2-9B
on ASAP Essay and C4 RealNewsLike. We vary the sampling strength to
evaluate their agreement across different recovery regimes.
Table~\ref{tab:osd16-recovery-boundary} shows that the two decoders differ
in message accuracy by at most 0.10 percentage points, while OSD-2 attains
the exact-ML objective value in at least 99.56\% of cases at every strength.

\begin{table}[H]
\centering
\setlength{\tabcolsep}{8pt}
\caption{OSD-2 and exact ML on 16-bit messages decoded from 64 tokens (\%).
The last column is the
fraction of cases in which OSD-2 attains the exact-ML objective value.}
\label{tab:osd16-recovery-boundary}
\begin{tabular}{crrr}
\toprule
Strength & OSD-2 recovery & Exact ML recovery & \shortstack{OSD reaches\\ML optimum} \\
\midrule
$s=0.2$ & 0.20 & 0.20 & 99.61 \\
$s=0.4$ & 6.84 & 6.88 & 99.56 \\
$s=0.6$ & 34.67 & 34.67 & 99.80 \\
$s=0.8$ & 72.66 & 72.56 & 99.85 \\
$s=1.0$ & 87.55 & 87.55 & 99.95 \\
\bottomrule
\end{tabular}
\end{table}
\endgroup

\section{Decoding-Margin View of Matched Unbiased Sampling}
\label{app:metric-ot}

{This section expands the main-text decoding metric for the sampling
analysis and noisy recovery proof.}  The metric is not an additional decoder and is not needed
to implement OSD.  It assigns, for a fixed final text and a candidate message,
the total local mismatch between the candidate codeword and the routed bits
constructed by the detector.

\subsection{From recovery margin to local Hamming cost}
\label{app:metric-ot-hamming-cost}

For a seed \(s\), let \(R_s=(j_{s,1},\ldots,j_{s,k})\in[N_c]^k,\quad
a_s\in\{0,1\}^k\).
For token \(t\), define the unmasked token label
\begin{equation}
\label{eq:metric-ot-unmasked-label}
z(s,t)=\phi(t)\oplus a_s .
\end{equation}
For a candidate message \(m\), let \(c(m)\in\mathcal C\subseteq\{0,1\}^{N_c}\)
be its codeword and define the {message label}
\begin{equation}
\label{eq:metric-ot-target-label}
q_s(m)=c(m)_{R_s}\oplus a_s .
\end{equation}
The local candidate-message decoding metric is
\begin{equation}
\label{eq:metric-ot-local-loss}
\begin{aligned}
f_s(t;m)
&=
d_H\!\left(\phi(t),q_s(m)\right) %
=
d_H\!\left(z(s,t),c(m)_{R_s}\right).
\end{aligned}
\end{equation}
For each position \(i\), the candidate {message label} in the main-text metric is
\(y_i(m)=q_{s_i}(m)\). For the detector-readable sequence
\({u_{n:L}}={((s_n,t_n),\ldots,(s_L,t_L))}\), write
\(R_{s_i}=(j_{i,1},\ldots,j_{i,k})\) and
\(z_i=z(s_i,t_i)\). Then the main-text metric in
Eq.~\eqref{eq:metric-ot-sequence-loss} can be expanded as
\begin{equation}
\label{eq:metric-ot-sequence-loss-expanded}
\begin{aligned}
D({u_{n:L}};m)
&=
\sum_{{i=n}}^{L} f_{s_i}(t_i;m) %
=
\sum_{{i=n}}^{L}\sum_{q=1}^{k}
\mathbf{1}\!\left\{
z_{i,q}\neq c_{j_{i,q}}(m)
\right\}.
\end{aligned}
\end{equation}

For a true message \(m\) and a competing message \(v\), define the recovery
margin
\begin{equation}
\label{eq:metric-ot-margin}
\Delta_{m,v}({u_{n:L}})
=
D({u_{n:L}};v)-D({u_{n:L}};m).
\end{equation}
A negative margin means that the competitor \(v\) has smaller loss than the true
message.  A smooth loss that penalizes small margins is
\begin{equation}
\label{eq:metric-ot-soft-loss}
L({u_{n:L}},m)
=
\log\!\left(
\frac{1}{|\mathcal M|-1}
\sum_{v\neq m}e^{-\Delta_{m,v}({u_{n:L}})}
\right).
\end{equation}
At one detector-readable unit \((s,t)\), let \(V\) be a uniformly sampled
competing message and define the one-step margin loss
\begin{equation}
\label{eq:metric-ot-one-step-loss}
\psi(s,t;m)
=
f_s(t;m)
+
\log\mathbb E_V[e^{-f_s(t;V)}].
\end{equation}

\begin{lemma}[Reduction to local Hamming distance]
\label{lem:metric-ot-hamming-reduction}
If the competing target pattern
\begin{equation}
\label{eq:metric-ot-competing-target}
c(V)_{R_s}\oplus a_s
\end{equation}
is uniform on \(\{0,1\}^k\), then \(\psi(s,t;m)\) differs from
\begin{equation}
\label{eq:metric-ot-hamming-loss}
d_H(\phi(t),q_s(m))
\end{equation}
by a constant independent of \(t\) and \(m\).
\end{lemma}

\begin{proof}
Under the uniformity assumption, \(f_s(t;V)
=d_H(\phi(t),c(V)_{R_s}\oplus a_s)\)
has the same distribution as the Hamming distance between a fixed \(k\)-bit
vector and a uniform \(k\)-bit vector.  This distribution depends only on \(k\),
so \(\mathbb E_V[e^{-f_s(t;V)}]\)
is constant in \(t\) and \(m\).  The only term depending on the true message and
the sampled token label is therefore
\(f_s(t;m)=d_H(\phi(t),q_s(m))\).
\end{proof}

Thus, at a generation step, minimizing the one-step recovery loss reduces to
minimizing
\begin{equation}
\label{eq:metric-ot-local-cost}
d_H(Y,X),
\qquad
Y=q_S(m),
\qquad
X=\phi(T).
\end{equation}
This gives the Hamming cost used by the main-text OT sampler.

\section{Optimal Transport}
\label{app:optimal-transport}

Optimal transport~\citep{peyre2019computational} studies how to match two probability distributions while
minimizing an expected transport cost. In the finite discrete case, let
\(\mu\) and \(\nu\) be distributions on finite sets \(\mathcal A\) and
\(\mathcal B\), and let \(C(a,b)\) be the cost of matching
\(a\in\mathcal A\) with \(b\in\mathcal B\). A coupling \(\pi\) is a joint
distribution on \(\mathcal A\times\mathcal B\) whose marginals are \(\mu\)
and \(\nu\):
\[
\sum_b \pi(a,b)=\mu(a), \qquad
\sum_a \pi(a,b)=\nu(b).
\]
The discrete optimal transport problem is
\[
\min_{\pi\in\Pi(\mu,\nu)}
\sum_{a,b}\pi(a,b)C(a,b),
\]
where \(\Pi(\mu,\nu)\) denotes the set of all couplings with these prescribed
marginals~\citep{peyre2019computational}. Thus, optimal transport gives a
minimum-cost way to couple two distributions while keeping both marginals fixed.

\begingroup
Let \(d=2^k\). The discrete problem has \(d^2=2^{2k}\) transport variables and
\(2d\) marginal constraints. We solve its entropically regularized form with
GPU Sinkhorn iterations~\citep{cuturi2013sinkhorn,peyre2019computational}; at
the experimental setting \(k=4\), each transport matrix is \(16\times16\).

\endgroup

\section{Recovery Theorem}
\label{app:robustness-analysis}

The noisy recovery analysis uses the decoding metric \(D\) in
Eq.~\eqref{eq:metric-ot-sequence-loss}.  This keeps the proof aligned with the
detector-side candidate-message loss: recovery succeeds when the true message
has smaller metric value than every incorrect message.  For a true message
\(m\) and a deterministic competitor \(v\neq m\), use the metric margin
{\(M_{m,v}:=\Delta_{m,v}(u_{n:L})\)} from Eq.~\eqref{eq:metric-ot-margin}.  When \(M_{m,v}>0\),
the true message \(m\) beats competitor \(v\).  A decoding error can occur only
if some deterministic competitor \(v\neq m\) has \(M_{m,v}\le 0\).

Perturbations change the routed bits available to the decoder.  Deletion removes
routed bits.  Replacement removes biased routed bits and may add zero-mean
routed bits.  Sampling mismatch flips routed bits.  Throughout this section, a
routed bit is indexed by \(o=(i,q)\), with routed coordinate
\(\ell_o=j_{i,q}\) and value \(z_o=z_{i,q}\).

\subsection{Pairwise margin decomposition}
\label{app:recovery-pairwise-decomposition}

\begin{lemma}[Pairwise margin decomposition]
\label{lem:recovery-pairwise-decomposition}
Fix a true message \(m\in\mathcal M\) and a deterministic competitor
\(v\in\mathcal M\setminus\{m\}\).  Let
\begin{equation}
\label{eq:recovery-codeword-difference-set}
\mathcal J_{m,v}
=
\{\ell\in[N_c]:c_\ell(m)\neq c_\ell(v)\}
\end{equation}
be the set of codeword coordinates on which the two messages differ.  For each
routed bit \(o=(i,q)\), define its pairwise margin contribution
\begin{equation}
\label{eq:recovery-routed-contribution}
X_o
:=
\mathbf 1\{z_o\neq c_{\ell_o}(v)\}
-
\mathbf 1\{z_o\neq c_{\ell_o}(m)\}.
\end{equation}
Then
\begin{equation}
\label{eq:recovery-margin-sum}
M_{m,v}
=
\sum_o X_o.
\end{equation}
Moreover, \(X_o=0\) whenever \(\ell_o\notin\mathcal J_{m,v}\), and
\(X_o\in\{-1,+1\}\) whenever \(\ell_o\in\mathcal J_{m,v}\).
\end{lemma}

\begin{proof}
Expand the two decoding metrics using
Eq.~\eqref{eq:metric-ot-sequence-loss-expanded} and subtract the candidate
losses.  For each routed bit \(o\), the corresponding term in the difference is
exactly \(X_o\).  If \(\ell_o\notin\mathcal J_{m,v}\), then
\(c_{\ell_o}(m)=c_{\ell_o}(v)\), so the two indicator losses are equal and
\(X_o=0\).  If \(\ell_o\in\mathcal J_{m,v}\), the candidate bits differ, so
\(z_o\) agrees with exactly one of them, giving contribution \(+1\) or \(-1\).
\end{proof}

Only routed bits with \(\ell_o\in\mathcal J_{m,v}\) can affect the pairwise
margin.  In the concentration bound below, \(a_{m,v}\) denotes the number of
biased routed bits among these routed bits, and \(b_{m,v}\) denotes the number
of zero-mean routed bits among these routed bits.  Thus \(a_{m,v}\) and
\(b_{m,v}\) are pair-specific counts; they do not count routed bits on
coordinates where \(c(m)\) and \(c(v)\) agree.

\subsection{Pairwise concentration}
\label{app:recovery-pairwise-concentration}

\begin{lemma}[Pairwise margin bound]
\label{lem:recovery-pairwise-bound}
Fix a true message \(m\in\mathcal M\) and a deterministic competitor
\(v\in\mathcal M\setminus\{m\}\).  Suppose that \(a_{m,v}\) biased routed bits
and \(b_{m,v}\) zero-mean routed bits are routed to \(\mathcal J_{m,v}\).  A
biased routed bit contributes \(+1\) with probability \(1-p\) and \(-1\) with
probability \(p\), where \(p\) is the routed-bit flip rate induced by matched
sampling, {with \(0\le p\le 1/2\)}.  A zero-mean routed bit contributes \(+1\) and \(-1\) with equal
probability.  If these routed-bit contributions are conditionally independent,
then
\begin{equation}
\label{eq:recovery-pairwise-margin-mean}
\mathbb E[M_{m,v}]
=
(1-2p)a_{m,v}
\end{equation}
and, when \(a_{m,v}+b_{m,v}>0\),
\begin{equation}
\label{eq:recovery-pairwise-margin-bound}
\Pr(M_{m,v}\le 0)
\le
\exp\!\left(
-\frac{(1-2p)^2a_{m,v}^2}{2(a_{m,v}+b_{m,v})}
\right).
\end{equation}
If \(a_{m,v}+b_{m,v}=0\), then no routed bit separates this pair and the bound
is understood as the trivial bound \(\Pr(M_{m,v}\le 0)\le 1\).
\end{lemma}

\begin{proof}
By Lemma~\ref{lem:recovery-pairwise-decomposition}, routed bits outside
\(\mathcal J_{m,v}\) contribute zero to the margin.  For a biased routed bit
inside \(\mathcal J_{m,v}\), \(\mathbb E[X_o]=1-2p\).  For a zero-mean routed
bit inside \(\mathcal J_{m,v}\), \(\mathbb E[X_o]=0\).  Therefore
\(\mathbb E[M_{m,v}]=(1-2p)a_{m,v}\).
Each nonzero routed-bit contribution satisfies \(X_o\in[-1,1]\).  Hoeffding's
inequality~\citep{vershynin2018high} gives
\[
\Pr(M_{m,v}\le 0)
\le
\exp\!\left(
-\frac{\mathbb E[M_{m,v}]^2}{2(a_{m,v}+b_{m,v})}
\right),
\]
which proves the result after substituting the mean.
\end{proof}

\subsection{Proof of Theorem~\ref{thm:main-noisy-recovery}}
\label{app:recovery-balanced-routing}

\paragraph{Theorem~\ref{thm:main-noisy-recovery} restated.}
Let \(\mathcal M=\{0,1\}^r\), and let
\(\mathcal C=\{c(m):m\in\mathcal M\}\).
Let \(A\) be the number of watermarked token positions whose
seed-dependent watermark relation is preserved after perturbation. On these
tokens, the sampled token label still follows the original target message label
with average bit-flip rate \(p\), so the corresponding routed-bit contributions
to the decoding margin have mean \(1-2p\). Since each token label contains
\(k\) routed bits, these positions provide \(kA\) biased routed-bit observations
before restricting to a pairwise codeword difference set. Let \(B\) be the
number of token positions whose seed-dependent watermark relation is broken by
perturbation, or that otherwise do not provide watermark information. On these
tokens, the corresponding routed-bit contributions are treated as zero-mean,
giving \(kB\) zero-mean routed-bit observations before the same restriction.

{The idealized uniform-routing model assumes exactly balanced counts:
for every competitor \(v\neq m\), the pair-specific numbers of biased and
zero-mean routed bits satisfy}
\begin{equation}
\label{eq:recovery-balanced-counts}
a_{m,v}
{=}
\frac{d_H(c(m),c(v))}{N_c}kA,
\qquad
b_{m,v}
{=}
\frac{d_H(c(m),c(v))}{N_c}kB.
\end{equation}
Define the effective routed-bit length
\begin{equation}
\label{eq:recovery-effective-routed-bit-length}
L_{\mathrm{eff}}
=
k(1-2p)^2\frac{A^2}{A+B}.
\end{equation}
If the codeword set has minimum distance
\begin{equation}
\label{eq:recovery-min-distance}
d_{\min}
=
\min_{m\neq v}d_H(c(m),c(v)),
\qquad
\Delta_{\min}=\frac{d_{\min}}{N_c},
\end{equation}
then, {under the noise model in
Lemma~\ref{lem:recovery-pairwise-bound}}, the exact decoding-metric minimizer
\begin{equation}
\label{eq:recovery-exact-minimizer}
\hat m_{\mathrm{exact}}
=
\arg\min_{v\in\mathcal M}D({u_{n:L}};v)
\end{equation}
satisfies
\begin{equation}
\label{eq:recovery-main-bound}
\Pr(\hat m_{\mathrm{exact}}\neq m)
\le
(2^r-1)
\exp\!\left(
-\frac12\Delta_{\min}L_{\mathrm{eff}}
\right).
\end{equation}

\begin{proof}
Substituting Eq.~\eqref{eq:recovery-balanced-counts} into
Lemma~\ref{lem:recovery-pairwise-bound} gives, for each \(v\neq m\),
\[
\Pr(M_{m,v}\le 0)
\le
\exp\!\left(
-\frac{d_H(c(m),c(v))}{2N_c}L_{\mathrm{eff}}
\right).
\]
If \(\hat m_{\mathrm{exact}}\neq m\), then there exists at least one \(v\neq m\)
such that
\(D({u_{n:L}};v)\le D({u_{n:L}};m)\), equivalently \(M_{m,v}\le 0\).  A union bound
therefore gives
\[
\Pr(\hat m_{\mathrm{exact}}\neq m)
\le
\sum_{v\neq m}
\exp\!\left(
-\frac{d_H(c(m),c(v))}{2N_c}L_{\mathrm{eff}}
\right).
\]
Using \(d_H(c(m),c(v))\ge d_{\min}\) and
\(|\mathcal M|-1=2^r-1\) yields Eq.~\eqref{eq:recovery-main-bound}.
\end{proof}

The bound in Eq.~\eqref{eq:recovery-main-bound} is the main-text recovery
guarantee for exact metric decoding under the uniform-routing model.  It shows
how the four quantities in the analysis enter exact recovery: \(r\) controls the
number of competing messages, \(\Delta_{\min}\) controls codeword separation,
\(p\) is the routed-bit flip rate induced by matched sampling on the preserved
token positions, and \(A,B\) determine the effective routed-bit length through
the numbers of preserved and uninformative token positions after perturbation.
The uniform-routing model is the analysis condition corresponding to the
approximately uniform spreading targeted by the keyed routes used in
implementation. The implemented decoder is OSD, and all reported experiments
evaluate this implemented routing-and-decoding pipeline directly.

\begingroup

\paragraph{Theory-to-practice validation.}
\label{app:theory-practice-validation}
The theorem predicts that recovery is governed by the effective evidence length
\(L_{\mathrm{eff}}\). The implemented pipeline realizes the analytical setting
approximately: keyed pseudorandom hashes provide near-uniform routing, actual
edits introduce correlated errors, and OSD-2 approximates exact metric
decoding. We evaluate whether the dependence predicted by the theorem remains
explanatory under these practical conditions.

For each condition \(g\), we compute
\begin{equation}
\label{eq:theory-practice-leff}
\overline L_{\mathrm{eff},g}
=
k(1-2\hat p_g)^2\frac{A^2}{A+B},
\end{equation}
where \(\hat p_g\) is estimated directly from the attack record without using
decoding correctness. We regress the smoothed error rate
\(\widetilde e_g=(E_g+0.5)/(n_g+1)\) as
\begin{equation}
\label{eq:theory-practice-regression}
-\log \widetilde e_g
=
\alpha+\beta\overline L_{\mathrm{eff},g}+\epsilon_g.
\end{equation}

\begin{table}[H]
\centering
\small
\setlength{\tabcolsep}{8pt}
\caption{Condition-level explanatory power under keyed routing, correlated
edits, and OSD-2 decoding.}
\label{tab:theory-practice-regression}
\begin{tabular}{lcc}
\toprule
Predictor & Spearman with exact recovery & Linearized-error \(R^2\) \\
\midrule
Nominal attack ratio \(q\) & $-0.308$ & $0.133$ \\
\(A^2/(A+B)\) & $0.349$ & $0.177$ \\
Full \(\overline L_{\mathrm{eff}}\) & \textbf{0.976} & \textbf{0.983} \\
\bottomrule
\end{tabular}
\end{table}

As shown in Table~\ref{tab:theory-practice-regression}, the full predictor
achieves a Spearman correlation of \(0.976\) and an \(R^2\) of \(0.983\),
substantially exceeding either nominal attack ratio or evidence quantity alone.
Its fitted slope, \(\hat\beta\approx0.0152>0\), also matches the direction
predicted by the theorem. These results show that the effective-evidence
dependence derived by the theorem closely explains recovery in the implemented
pipeline, even when its analytical conditions are realized only approximately.

\endgroup

\begingroup
\paragraph{Numerical recovery bounds.}
We numerically evaluate the recovery lower-bound expression in
Eq.~\eqref{eq:recovery-main-bound} under its analytical assumptions,
using the measured $p,A,B$ for each attacked text:
\[
\ell(p,A,B)=\max\!\left\{0,\,
1-(2^r-1)\exp\!\left[-\frac{d_{\min}}{2N_c}
k(1-2p)^2\frac{A^2}{A+B}\right]\right\}.
\]
We use $s=1$, $k=4$, a 32-bit payload, a 64-bit codeword with
$d_{\min}=10$, a 512-token generation budget, and 5\% token-level mixed
edits. Table~\ref{tab:numerical-recovery-bound} reports the results on
ASAP Essay and C4 RealNewsLike. The mean lower bound is about 20\% for
each model, while both recover more than 95\% of the messages.

\begin{table}[H]
\centering
\small
\setlength{\tabcolsep}{9pt}
\caption{Numerical recovery lower bounds and empirical exact-message
recovery under 5\% token-level mixed edits. Values are percentages.}
\label{tab:numerical-recovery-bound}
\begin{tabular}{lrr}
\toprule
Model & Mean evaluated lower bound & Empirical recovery \\
\midrule
Llama-3.1-8B & 21.92 & 95.80 \\
Gemma-2-9B & 19.31 & 98.73 \\
\bottomrule
\end{tabular}
\vspace{-4mm}
\end{table}

{The proof uses Hoeffding's inequality for each competing codeword and a union bound that ignores overlap among the resulting error events. We leave a tighter analysis using Chernoff bounds and accounting for this overlap to future work.}
\endgroup

\begingroup

\section{False Attribution}
\label{app:false-attribution-rejection}

Both watermarked and no-watermark texts are passed through the same decoder.
For detector observations \(u\), {let \(\mathcal M_{\mathrm{OSD}}(u)\) be
the candidate messages enumerated by OSD. Define the decoded message and its
normalized metric value as}
\begin{equation}
{\widehat m(u)=\arg\min_{m\in\mathcal M_{\mathrm{OSD}}(u)}D(u;m)},
\qquad
{D^\star(u)=\frac{D\bigl(u;\widehat m(u)\bigr)}{k|u|}},
\end{equation}
where \(D\) is the decoding metric in
Eq.~\eqref{eq:metric-ot-sequence-loss}, {and \(|u|\) is the number of
detector-readable token observations}. A threshold \(\tau\) is calibrated on
no-watermark text for an FPR of 1\%. Presence is then decided by
\begin{equation}
\widehat W(u)=\mathbf{1}\!\left\{D^\star(u)\leq\tau\right\}.
\end{equation}
Thus decoding supplies the presence statistic for either input type, while the
threshold separates watermarked from no-watermark text.

\endgroup

\begingroup
\section{Limitations and Discussions}
\label{app:limit_dis}
\subsection{Against Strong Paraphrasing}
\label{app:paraphrasing-limitation}

\name\ uses a token-level carrier whose extracted bits and routes depend on
local token identities and prefixes. Strong semantic paraphrasing can replace
most tokens and reorder the text, changing both the extracted token bits and
the prefix-dependent routes; the original watermark evidence then disappears.
This failure cannot be repaired by changing an existing decoder parameter,
because the carrier itself is no longer preserved. The present method therefore
does not claim robustness to strong paraphrasing. It nevertheless gives the
best recovery among the evaluated baselines under the milder paraphrasing
settings in Table~\ref{tab:paraphrase-both}; stronger settings substantially
reduce recovery for all evaluated token-level methods.
\endgroup

{
\subsection{Loose Lower Bound}
\label{app:loosebound}
Our results in Table \ref{tab:numerical-recovery-bound} show the gap between empirical recovery and recovery lower bound in Theorem \ref{thm:main-noisy-recovery} is substantial.
We analyze several factors that indicate the lower bound is conservative.

{\bf Lemma 4 uses Hoeffding’s inequality for each competing codeword.} It bounds the probability that the competitor scores at least as well as the true codeword. A Chernoff bound tailored to the flip probabilities of preserved and noisy bits could sharpen this estimate.

{\bf Theorem \ref{thm:main-noisy-recovery} applies a union bound over all competing codewords.} Two competitors can differ from the true codeword at some of the same coordinates, so the same flipped bits can favor both. The union bound counts these overlapping events separately.

Combining sharper pairwise estimates with an analysis of how often these errors overlap would require a more detailed treatment of the codeword structure. We leave this tighter finite-length analysis of message recovery to future work.
}

\section{Detailed Experimental Settings}
\label{app:experimental-details}

\paragraph{Generation settings.}
Open-ended generation uses temperature 1.0 and top-$k=64$, with
\texttt{min\_new\_tokens}=128 and \texttt{max\_new\_tokens}=512. We use the same
LLM generation settings, prefix length 2, and prefix-repetition masking for all
methods. {Except for the generation-overhead} { and  CPU decoding benchmarks}, all experiments
were run on a single NVIDIA A100 80GB GPU.

\paragraph{Baseline and method settings.}
All baselines use the authors' official implementations. Method-specific
settings are $\gamma=0.5$ and $\delta\in\{1,2\}$ for
MPAC~\citep{yoo2023robust} and SegMark~\citep{qu2025provably}, 10 layers for
BiMark~\citep{feng2025bimark}. For \name, the trade-off
sweep varies $s$ in
$P_s=(1-s)P_T+sP_{\mathrm{OT}}$, where $P_{\mathrm{OT}}$ is the OT-sampling
distribution in Eq.~\eqref{eq:design-sampling-rule}. We set $k=4$, use a
random linear-code generator matrix $G$ with codeword length $N_c=2r$, and run
order-2 OSD. {The GPU OT implementation uses Sinkhorn
iterations with at most 200 steps.}

\paragraph{PPL evaluation.}
PPL is computed with a separate Qwen3-14B base model~\citep{yang2025qwen3}; for
the main payload sweep, we report median PPL at 256 tokens.

\section{Additional Experiments}
\label{app:full experiment}

\begingroup
\setlength{\intextsep}{6pt plus 1pt minus 1pt}
\captionsetup{skip=5pt}

\begingroup
\subsection{Generation overhead}
\label{app:generation-overhead}
We measure token throughput and batch generation time on an NVIDIA
RTX 5080 with top-$k=64$, temperature 1.0, and 128 generated tokens per
prompt. Each configuration uses one warmup and three timed runs.
Table~\ref{tab:generation-overhead} reports token throughput and its
relative reduction under OT sampling.

\begin{table}[H]
\centering
\footnotesize
\setlength{\tabcolsep}{4pt}
\caption{{End-to-end generation throughput and OT slowdown (batch sizes 1, 4, and 8).}}
\label{tab:generation-overhead}
\begin{tabular}{lrrrr}
\toprule
Model & Batch & No watermark tok/s & OT tok/s & Slowdown \\
\midrule
Qwen3-4B-Base & 1 & 60.31 & 56.36 & 6.55\% \\
Qwen3-4B-Base & 4 & 200.79 & 189.68 & 5.54\% \\
Qwen3-4B-Base & 8 & 374.75 & 350.42 & 6.49\% \\
Llama-3.1-8B (4-bit) & 1 & 71.25 & 67.73 & 4.93\% \\
Llama-3.1-8B (4-bit) & 4 & 84.94 & 82.08 & 3.36\% \\
Llama-3.1-8B (4-bit) & 8 & 165.45 & 160.60 & 2.94\% \\
\bottomrule
\end{tabular}
\end{table}

For the stage-profiled runs in Table~\ref{tab:generation-overhead-detailed},
we use 200 Sinkhorn iterations and record both the time for the entire
batch and the cumulative Sinkhorn time over all 128 generation steps.
Timings exclude model loading and warmup and include CUDA synchronization
for stage profiling.

\begin{table}[H]
\centering
\footnotesize
\setlength{\tabcolsep}{4pt}
\caption{End-to-end generation and Sinkhorn times. Times are for the entire
batch; slowdown is $1-t_{\mathrm{No\ watermark}}/t_{\mathrm{OT}}$.
Sinkhorn time is cumulative over all 128 generation steps.
The 4-bit label denotes model-weight quantization.}
\label{tab:generation-overhead-detailed}
\begin{tabular}{lrrrrr}
\toprule
Model & Batch & No watermark (s) & OT (s) & Slowdown & Sinkhorn (ms) \\
\midrule
Qwen3-4B & 1 & 2.2146 & 2.3789 & 6.91\% & 14.76 \\
Qwen3-4B & 8 & 2.8592 & 3.0273 & 5.55\% & 16.81 \\
Qwen3-4B & 128 & 8.3566 & 8.6361 & 3.24\% & 18.78 \\
Llama-3.1-8B (4-bit) & 1 & 1.8224 & 1.9918 & 8.50\% & 15.19 \\
Llama-3.1-8B (4-bit) & 8 & 6.5370 & 6.7365 & 2.96\% & 16.72 \\
Llama-3.1-8B (4-bit) & 224 & 18.9483 & 19.3838 & 2.25\% & 24.01 \\
\bottomrule
\end{tabular}
\end{table}

The token-throughput reduction is 2.94--6.55\% in
Table~\ref{tab:generation-overhead} and 2.25--8.50\% in the stage-profiled
runs. Sinkhorn accounts for approximately 5.5--10\% of the added wall-clock
time; the remaining overhead includes routing and state maintenance,
filtering, top-$k$ selection, target construction, and logits rewriting.

On a single thread of a local AMD Ryzen 9 9900X CPU, OSD-2 decoding of a
32-bit message from a 256-token text took 4.49~ms on average.
\endgroup

\subsection{Impact of Parameters}
\label{app:experimental-parameters}

\paragraph{Impact of parameter $k$.}
We vary $k$ on Llama-3.1-8B/C4 and show results in Table \ref{tab:k-sensitivity}. We see that accuracy remains between 90\% and 94\% for $k\geq4$. We use $k=4$.

\paragraph{Impact of codeword length $N_c$.}
We vary $N_c$ for a 32-bit payload on 256-token Llama-3.1-8B/C4 generations. Results in Table \ref{tab:nc-sensitivity} show
the default $N_c=2r=64$ gives the highest accuracy. %

\begin{table}[H]
\centering
\begin{minipage}[t]{0.52\linewidth}
\centering
\caption{Sensitivity to $k$.}
\label{tab:k-sensitivity}
\begin{tabular}{rrr}
\toprule
$k$ & Message accuracy & Median PPL \\
\midrule
2 & 73.25\% & 9.196 \\
4 & 91.00\% & 10.259 \\
6 & 90.00\% & 10.259 \\
8 & 94.00\% & 11.092 \\
\bottomrule
\end{tabular}
\end{minipage}\hfill
\begin{minipage}[t]{0.45\linewidth}
\centering
\caption{Sensitivity to $N_c$.}
\label{tab:nc-sensitivity}
\begin{tabular}{rr}
\toprule
$N_c$ & Message accuracy \\
\midrule
48 & 95.49\% \\
64 & \textbf{96.08\%} \\
96 & 95.69\% \\
\bottomrule
\end{tabular}
\end{minipage}
\end{table}

\endgroup

\begingroup
\setlength{\intextsep}{4pt plus 1pt minus 1pt}
\captionsetup{skip=4pt}
\renewcommand{\arraystretch}{0.92}
\subsection{Full Raw Payload Tables}
\label{app:full-payload-length-sweeps}
\noindent The following Tables \ref{tab:appendix-payload-llama-asap}-\ref{tab:appendix-payload-gemma-c4} report the full fixed-length payload grid over target decoding lengths $\{64,128,256,512\}$ and payloads $\{16,32,48,64\}$.
They keep only message accuracy and bit accuracy, reported in percent;
the corresponding PPL values are collected separately in Table~\ref{tab:appendix-ppl-reference}. No-watermark rows are omitted here because they do not carry decoding metrics. Bit accuracy around 50\% is close to random guessing over bits.

\begin{table}[H]
\centering
\caption{Full raw payload grid for Llama-3.1-8B on ASAP-essay. {Each token block reports results at the indicated decoding length.} Entries are message accuracy / bit accuracy in percent.}
\label{tab:appendix-payload-llama-asap}
\scriptsize
\setlength{\tabcolsep}{1.1pt}
\begin{tabular*}{\linewidth}{@{\extracolsep{\fill}}lrrrr@{\hspace{6pt}}rrrr@{}}
\toprule
 & \multicolumn{4}{c}{64 tokens} & \multicolumn{4}{c}{128 tokens} \\
\cmidrule(lr){2-5}\cmidrule(lr){6-9}
Method & 16-bit & 32-bit & 48-bit & 64-bit & 16-bit & 32-bit & 48-bit & 64-bit \\
\midrule
MPAC $\delta=1$ & 1.4/74.5 & 0.0/67.0 & 0.0/63.0 & 0.0/60.9 & 3.7/81.5 & 0.0/73.9 & 0.0/68.9 & 0.0/66.1 \\
MPAC $\delta=2$ & 17.0/88.8 & 0.0/79.4 & 0.0/74.0 & 0.0/69.6 & 48.8/95.5 & 2.5/88.5 & 0.0/83.0 & 0.0/78.9 \\
BiMark & 34.2/92.6 & 0.4/82.3 & 0.0/73.9 & 0.0/67.9 & 72.3/97.6 & 9.8/91.6 & 0.4/84.0 & 0.0/77.6 \\
SegMark $\delta=1$ & 0.4/57.7 & 0.0/50.9 & 0.0/49.6 & 0.0/49.7 & 4.7/64.6 & 0.0/54.6 & 0.0/50.7 & 0.0/49.8 \\
SegMark $\delta=2$ & 17.6/71.3 & 0.4/57.8 & 0.0/52.0 & 0.0/49.7 & 54.7/84.0 & 7.4/69.2 & 0.0/57.8 & 0.0/52.6 \\
{XMark $\delta=2$} & {17.58/85.8} & {0.00/74.6} & {0/65.3} & {0/62.5} & {48.24/93.5} & {1.56/85.0} & {0/75.8} & {0/71.5} \\
\name\ $s=0.2$ & 0.0/57.6 & 0.0/56.3 & 0.0/54.8 & 0.0/54.3 & 1.2/62.5 & 0.0/58.9 & 0.0/56.8 & 0.0/56.5 \\
\name\ $s=0.4$ & 7.0/68.6 & 0.0/62.2 & 0.0/60.4 & 0.0/58.5 & 35.0/79.5 & 1.6/68.1 & 0.0/64.8 & 0.0/62.0 \\
\name\ $s=0.6$ & 41.4/82.2 & 2.0/68.9 & 0.0/65.6 & 0.0/63.2 & 82.0/94.9 & 24.4/78.7 & 2.1/70.5 & 0.0/66.4 \\
\name\ $s=0.8$ & 78.9/94.4 & 19.1/77.0 & 1.6/70.1 & 0.0/67.1 & 97.5/99.2 & 76.0/93.4 & 28.9/80.1 & 6.1/72.5 \\
\name\ $s=1.0$ & 93.6/98.2 & 47.7/86.3 & 9.6/74.6 & 0.8/70.1 & 98.4/99.5 & 94.1/98.4 & 69.3/91.6 & 29.5/80.6 \\
\midrule
\addlinespace[2pt]
 & \multicolumn{4}{c}{256 tokens} & \multicolumn{4}{c}{512 tokens} \\
\cmidrule(lr){2-5}\cmidrule(lr){6-9}
Method & 16-bit & 32-bit & 48-bit & 64-bit & 16-bit & 32-bit & 48-bit & 64-bit \\
\midrule
MPAC $\delta=1$ & 22.3/90.0 & 0.6/81.2 & 0.0/77.9 & 0.0/72.6 & 49.8/94.7 & 6.7/88.3 & 0.0/83.3 & 0.0/79.8 \\
MPAC $\delta=2$ & 89.1/99.1 & 29.7/95.8 & 5.1/93.3 & 0.3/87.8 & 98.2/99.6 & 73.5/98.6 & 35.6/97.2 & 9.1/95.1 \\
BiMark & 93.0/99.3 & 48.4/96.9 & 13.7/94.4 & 0.5/87.4 & 95.5/99.4 & 80.3/98.4 & 50.2/96.8 & 18.2/95.3 \\
SegMark $\delta=1$ & 16.8/72.8 & 1.2/60.2 & 0.0/52.6 & 0.0/50.1 & 45.6/83.9 & 8.1/74.2 & 0.0/68.4 & 0.0/65.7 \\
SegMark $\delta=2$ & 82.4/94.0 & 56.5/89.0 & 18.0/73.9 & 1.2/64.5 & 88.7/95.6 & 83.3/94.8 & 54.8/91.6 & 32.9/88.7 \\
{XMark $\delta=2$} & {67.62/95.8} & {15.23/89.1} & {2.37/89.5} & {0/85.1} & {88.09/98.4} & {53.13/96.2} & {18.34/93.7} & {2.22/88.8} \\
\name\ $s=0.2$ & 6.2/67.0 & 0.2/61.8 & 0.0/60.4 & 0.0/58.8 & 18.3/72.8 & 0.8/65.0 & 0.0/61.8 & 0.0/61.3 \\
\name\ $s=0.4$ & 74.0/92.5 & 16.8/75.6 & 2.3/70.4 & 0.0/65.8 & 88.0/96.1 & 59.3/87.8 & 22.4/77.8 & 4.1/71.4 \\
\name\ $s=0.6$ & 95.9/98.7 & 76.8/93.6 & 50.1/86.6 & 6.8/73.5 & 96.4/99.5 & 90.4/97.0 & 81.6/94.4 & 62.1/89.7 \\
\name\ $s=0.8$ & 98.8/99.6 & 94.9/98.5 & 88.6/96.8 & 57.4/88.6 & 98.9/99.6 & 95.6/98.9 & 92.2/97.7 & 86.8/96.3 \\
\name\ $s=1.0$ & 98.4/99.5 & 96.3/98.9 & 94.1/98.0 & 80.7/94.3 & 98.9/99.6 & 96.8/98.8 & 94.8/98.5 & 91.9/97.3 \\
\bottomrule
\end{tabular*}
\end{table}

\begin{table}[H]
\centering
\caption{Full raw payload grid for Llama-3.1-8B on C4 RealNewsLike. {Each token block reports results at the indicated decoding length.} Entries are message accuracy / bit accuracy in percent.
}
\label{tab:appendix-payload-llama-c4}
\scriptsize
\setlength{\tabcolsep}{1.1pt}
\begin{tabular*}{\linewidth}{@{\extracolsep{\fill}}lrrrr@{\hspace{6pt}}rrrr@{}}
\toprule
 & \multicolumn{4}{c}{64 tokens} & \multicolumn{4}{c}{128 tokens} \\
\cmidrule(lr){2-5}\cmidrule(lr){6-9}
Method & 16-bit & 32-bit & 48-bit & 64-bit & 16-bit & 32-bit & 48-bit & 64-bit \\
\midrule
MPAC $\delta=1$ & 0.8/72.7 & 0.0/65.4 & 0.0/62.1 & 0.0/59.7 & 3.1/80.2 & 0.0/72.0 & 0.0/67.4 & 0.0/64.6 \\
MPAC $\delta=2$ & 9.0/85.3 & 0.0/75.6 & 0.0/71.2 & 0.0/67.8 & 38.9/93.1 & 0.6/84.9 & 0.0/80.6 & 0.0/76.5 \\
BiMark & 19.5/89.9 & 0.0/79.7 & 0.0/73.3 & 0.0/67.9 & 62.9/96.7 & 4.7/89.7 & 0.0/83.4 & 0.0/77.8 \\
SegMark $\delta=1$ & 0.8/58.9 & 0.0/51.2 & 0.0/49.8 & 0.0/50.7 & 4.3/66.0 & 0.0/53.2 & 0.0/50.4 & 0.0/50.4 \\
SegMark $\delta=2$ & 14.1/72.5 & 0.0/57.3 & 0.0/51.4 & 0.0/50.4 & 51.9/86.1 & 10.5/69.4 & 0.0/57.3 & 0.0/51.6 \\
{XMark $\delta=2$} & {9.38/82.5} & {0.00/71.8} & {0/65.1} & {0/62.2} & {41.41/92.5} & {1.76/82.2} & {0/72.4} & {0/70.1} \\
\name\ $s=0.2$ & 0.0/58.3 & 0.0/56.0 & 0.0/54.3 & 0.0/54.3 & 0.8/61.5 & 0.0/58.0 & 0.0/56.7 & 0.0/55.7 \\
\name\ $s=0.4$ & 6.2/65.9 & 0.0/61.1 & 0.0/59.4 & 0.0/58.8 & 22.1/74.4 & 0.2/65.0 & 0.0/62.4 & 0.0/61.7 \\
\name\ $s=0.6$ & 30.1/77.9 & 1.4/67.0 & 0.0/64.2 & 0.0/62.7 & 71.7/91.8 & 13.7/74.7 & 1.6/69.6 & 0.0/66.2 \\
\name\ $s=0.8$ & 64.1/88.9 & 10.9/73.4 & 0.2/68.1 & 0.0/65.4 & 91.8/97.4 & 60.7/88.9 & 18.6/77.4 & 2.1/70.9 \\
\name\ $s=1.0$ & 77.5/93.0 & 28.3/79.4 & 4.5/71.4 & 0.0/68.5 & 95.1/98.3 & 81.1/94.3 & 46.9/85.5 & 15.8/76.5 \\
\midrule
\addlinespace[2pt]
 & \multicolumn{4}{c}{256 tokens} & \multicolumn{4}{c}{512 tokens} \\
\cmidrule(lr){2-5}\cmidrule(lr){6-9}
Method & 16-bit & 32-bit & 48-bit & 64-bit & 16-bit & 32-bit & 48-bit & 64-bit \\
\midrule
MPAC $\delta=1$ & 13.3/87.5 & 0.2/79.3 & 0.0/76.4 & 0.0/71.7 & 50.2/94.9 & 3.4/88.1 & 0.0/83.2 & 0.0/79.8 \\
MPAC $\delta=2$ & 77.9/98.1 & 13.7/93.0 & 1.8/90.9 & 0.0/85.8 & 96.7/99.6 & 58.7/98.0 & 20.7/95.9 & 2.9/93.4 \\
BiMark & 88.7/99.0 & 35.0/96.0 & 9.0/93.9 & 0.0/88.5 & 98.2/99.8 & 82.6/99.0 & 49.5/97.8 & 13.9/95.9 \\
SegMark $\delta=1$ & 16.4/75.0 & 0.4/59.3 & 0.0/51.5 & 0.0/50.3 & 58.3/88.4 & 4.4/74.3 & 0.0/70.4 & 0.0/65.5 \\
SegMark $\delta=2$ & 82.4/94.4 & 60.2/90.3 & 16.4/75.9 & 1.9/62.1 & 91.0/96.1 & 82.7/94.8 & 59.9/92.1 & 30.9/89.1 \\
{XMark $\delta=2$} & {68.46/95.5} & {13.92/89.1} & {0.91/82.7} & {0/79.9} & {91.41/99.0} & {53.91/96.2} & {19.54/95.5} & {2.45/88.7} \\
\name\ $s=0.2$ & 4.9/65.8 & 0.0/60.8 & 0.0/59.4 & 0.0/58.3 & 17.1/72.7 & 0.0/64.4 & 0.0/62.8 & 0.0/61.7 \\
\name\ $s=0.4$ & 62.7/88.9 & 9.2/72.1 & 0.9/69.2 & 0.0/66.6 & 90.7/97.3 & 55.4/87.8 & 15.7/76.2 & 1.8/71.5 \\
\name\ $s=0.6$ & 93.8/98.0 & 67.0/90.8 & 41.0/84.4 & 3.9/72.3 & 97.6/99.2 & 93.8/98.2 & 83.2/95.4 & 57.4/88.7 \\
\name\ $s=0.8$ & 96.7/98.9 & 90.4/97.1 & 81.9/95.0 & 45.6/85.6 & 98.0/99.3 & 97.3/99.0 & 95.2/98.5 & 90.1/97.3 \\
\name\ $s=1.0$ & 97.9/99.4 & 94.9/98.5 & 92.4/97.7 & 78.5/94.2 & 98.6/99.4 & 97.6/99.2 & 96.6/98.9 & 94.2/98.3 \\
\bottomrule
\end{tabular*}
\end{table}

\begin{table}[H]
\centering
\caption{Full raw payload grid for Gemma-2-9B on ASAP-essay. {Each token block reports results at the indicated decoding length.} Entries are message accuracy / bit accuracy in percent.}
\label{tab:appendix-payload-gemma-asap}
\scriptsize
\setlength{\tabcolsep}{1.1pt}
\begin{tabular*}{\linewidth}{@{\extracolsep{\fill}}lrrrr@{\hspace{6pt}}rrrr@{}}
\toprule
 & \multicolumn{4}{c}{64 tokens} & \multicolumn{4}{c}{128 tokens} \\
\cmidrule(lr){2-5}\cmidrule(lr){6-9}
Method & 16-bit & 32-bit & 48-bit & 64-bit & 16-bit & 32-bit & 48-bit & 64-bit \\
\midrule
MPAC $\delta=1$ & 1.4/74.5 & 0.0/67.3 & 0.0/63.9 & 0.0/61.6 & 3.7/82.4 & 0.0/74.4 & 0.0/70.1 & 0.0/66.9 \\
MPAC $\delta=2$ & 14.6/88.9 & 0.0/79.7 & 0.0/74.3 & 0.0/70.3 & 57.0/96.5 & 2.9/89.3 & 0.0/83.9 & 0.0/80.1 \\
BiMark & 32.0/92.9 & 0.2/82.5 & 0.0/74.2 & 0.0/68.3 & 75.4/98.2 & 9.8/92.1 & 0.2/84.4 & 0.0/77.9 \\
SegMark $\delta=1$ & 0.7/59.3 & 0.0/52.5 & 0.0/51.7 & 0.0/50.4 & 4.5/63.8 & 0.0/55.1 & 0.0/51.2 & 0.0/48.9 \\
SegMark $\delta=2$ & 17.3/70.9 & 0.6/56.5 & 0.0/50.9 & 0.0/49.8 & 62.7/90.0 & 9.8/73.2 & 0.1/56.9 & 0.0/53.3 \\
{XMark $\delta=2$} & {16.60/85.9} & {0.00/74.6} & {0/65.8} & {0/67.8} & {52.93/94.3} & {2.15/85.7} & {0/72.6} & {0/75.5} \\
\name\ $s=0.2$ & 0.4/59.2 & 0.0/56.3 & 0.0/55.6 & 0.0/54.6 & 1.0/62.8 & 0.0/59.3 & 0.0/57.1 & 0.0/56.2 \\
\name\ $s=0.4$ & 9.0/68.6 & 0.0/63.0 & 0.0/60.4 & 0.0/59.2 & 31.6/79.5 & 1.0/67.5 & 0.0/64.4 & 0.0/62.1 \\
\name\ $s=0.6$ & 39.8/81.9 & 1.8/68.8 & 0.0/65.5 & 0.0/63.3 & 85.0/95.7 & 26.8/79.5 & 1.4/70.6 & 0.0/67.3 \\
\name\ $s=0.8$ & 84.6/95.3 & 20.1/77.3 & 1.2/69.6 & 0.0/67.2 & 98.4/99.6 & 78.5/94.7 & 28.7/81.3 & 3.9/72.7 \\
\name\ $s=1.0$ & 94.5/98.7 & 48.0/86.7 & 9.6/74.5 & 0.0/70.1 & 99.4/99.8 & 96.1/99.1 & 72.3/92.9 & 26.0/81.1 \\
\midrule
\addlinespace[2pt]
 & \multicolumn{4}{c}{256 tokens} & \multicolumn{4}{c}{512 tokens} \\
\cmidrule(lr){2-5}\cmidrule(lr){6-9}
Method & 16-bit & 32-bit & 48-bit & 64-bit & 16-bit & 32-bit & 48-bit & 64-bit \\
\midrule
MPAC $\delta=1$ & 20.9/90.6 & 0.4/82.8 & 0.0/79.1 & 0.0/73.6 & 55.7/95.8 & 5.4/90.1 & 0.9/84.5 & 0.0/81.2 \\
MPAC $\delta=2$ & 89.5/99.3 & 30.3/96.2 & 4.4/93.7 & 0.3/89.0 & 98.7/99.9 & 78.6/99.2 & 34.5/97.8 & 9.2/96.0 \\
BiMark & 94.5/99.6 & 50.8/97.4 & 16.8/95.1 & 0.3/87.8 & 95.4/99.7 & 84.4/98.8 & 50.4/97.6 & 21.8/95.7 \\
SegMark $\delta=1$ & 19.3/78.5 & 1.7/58.8 & 0.0/52.9 & 0.0/50.7 & 51.6/86.5 & 9.7/76.5 & 0.0/68.2 & 0.0/64.8 \\
SegMark $\delta=2$ & 89.7/96.1 & 59.2/89.8 & 21.4/76.2 & 2.0/65.3 & 91.8/96.7 & 86.7/95.3 & 58.3/93.1 & 35.8/90.5 \\
{XMark $\delta=2$} & {70.11/96.4} & {15.62/90.0} & {2.67/89.7} & {0/88.1} & {92.19/98.9} & {55.66/96.9} & {15.48/92.2} & {3.67/91.1} \\
\name\ $s=0.2$ & 6.2/67.0 & 0.0/61.9 & 0.0/60.3 & 0.0/58.3 & 21.6/74.9 & 0.8/65.2 & 0.0/62.3 & 0.0/61.0 \\
\name\ $s=0.4$ & 73.8/92.3 & 11.7/74.3 & 1.8/70.1 & 0.0/66.8 & 94.9/98.2 & 55.1/87.7 & 17.3/76.9 & 1.9/71.3 \\
\name\ $s=0.6$ & 98.8/99.7 & 81.6/95.4 & 54.7/88.4 & 7.3/74.3 & 98.7/99.6 & 96.0/99.0 & 88.4/96.8 & 68.8/91.9 \\
\name\ $s=0.8$ & 100.0/100.0 & 98.2/99.5 & 92.4/98.1 & 58.5/89.4 & 100.0/100.0 & 98.4/99.6 & 96.3/98.8 & 93.9/98.3 \\
\name\ $s=1.0$ & 100.0/100.0 & 98.8/99.7 & 97.6/99.4 & 91.2/97.5 & 100.0/100.0 & 99.2/99.7 & 98.3/99.6 & 97.5/99.3 \\
\bottomrule
\end{tabular*}
\end{table}

\begin{table}[H]
\centering
\caption{Full raw payload grid for Gemma-2-9B on C4 RealNewsLike. {Each token block reports results at the indicated decoding length.} Entries are message accuracy / bit accuracy in percent.}
\label{tab:appendix-payload-gemma-c4}
\scriptsize
\setlength{\tabcolsep}{1.1pt}
\begin{tabular*}{\linewidth}{@{\extracolsep{\fill}}lrrrr@{\hspace{6pt}}rrrr@{}}
\toprule
 & \multicolumn{4}{c}{64 tokens} & \multicolumn{4}{c}{128 tokens} \\
\cmidrule(lr){2-5}\cmidrule(lr){6-9}
Method & 16-bit & 32-bit & 48-bit & 64-bit & 16-bit & 32-bit & 48-bit & 64-bit \\
\midrule
MPAC $\delta=1$ & 0.4/72.1 & 0.0/65.6 & 0.0/62.7 & 0.0/60.4 & 3.7/80.8 & 0.0/73.2 & 0.0/68.6 & 0.0/65.6 \\
MPAC $\delta=2$ & 11.1/86.5 & 0.0/76.8 & 0.0/72.0 & 0.0/68.7 & 39.8/94.1 & 2.7/86.6 & 0.0/81.2 & 0.0/77.4 \\
BiMark & 22.5/89.9 & 0.2/79.9 & 0.0/73.1 & 0.0/68.0 & 64.1/96.9 & 4.7/89.8 & 0.0/83.6 & 0.0/77.9 \\
SegMark $\delta=1$ & 0.7/59.2 & 0.0/52.2 & 0.0/49.3 & 0.0/49.5 & 5.0/67.2 & 0.0/53.9 & 0.0/51.2 & 0.0/49.9 \\
SegMark $\delta=2$ & 13.5/71.6 & 0.0/56.2 & 0.0/52.1 & 0.0/50.1 & 53.8/87.8 & 10.7/70.5 & 0.0/57.2 & 0.0/51.1 \\
{XMark $\delta=2$} & {10.16/82.4} & {0.00/72.3} & {0/65.0} & {0/64.3} & {41.41/92.8} & {0.39/82.8} & {0/71.4} & {0/70.8} \\
\name\ $s=0.2$ & 0.4/58.1 & 0.0/55.7 & 0.0/54.8 & 0.0/54.4 & 1.0/61.5 & 0.0/58.6 & 0.0/56.4 & 0.0/56.0 \\
\name\ $s=0.4$ & 5.1/67.1 & 0.0/62.3 & 0.0/59.7 & 0.0/58.7 & 23.2/75.8 & 0.2/65.4 & 0.0/63.0 & 0.0/60.8 \\
\name\ $s=0.6$ & 27.3/77.5 & 0.8/66.3 & 0.0/64.2 & 0.0/62.1 & 72.3/92.1 & 13.7/74.4 & 0.6/68.6 & 0.0/65.6 \\
\name\ $s=0.8$ & 63.1/89.2 & 8.8/72.8 & 0.2/68.1 & 0.0/66.5 & 94.9/98.3 & 57.0/88.5 & 15.0/76.7 & 2.0/71.5 \\
\name\ $s=1.0$ & 84.6/95.5 & 29.9/80.6 & 5.7/72.2 & 0.4/69.2 & 98.4/99.5 & 85.9/96.4 & 49.4/86.9 & 12.5/76.8 \\
\midrule
\addlinespace[2pt]
 & \multicolumn{4}{c}{256 tokens} & \multicolumn{4}{c}{512 tokens} \\
\cmidrule(lr){2-5}\cmidrule(lr){6-9}
Method & 16-bit & 32-bit & 48-bit & 64-bit & 16-bit & 32-bit & 48-bit & 64-bit \\
\midrule
MPAC $\delta=1$ & 18.0/89.1 & 0.0/80.5 & 0.0/77.2 & 0.0/72.3 & 51.3/95.6 & 2.3/88.1 & 0.0/83.6 & 0.0/80.0 \\
MPAC $\delta=2$ & 80.5/98.6 & 19.7/94.2 & 3.6/91.5 & 0.0/86.6 & 97.7/99.8 & 72.0/98.8 & 24.3/96.7 & 4.7/94.3 \\
BiMark & 91.6/99.4 & 36.1/96.4 & 9.5/94.2 & 0.0/88.6 & 99.7/100.0 & 82.6/99.4 & 45.5/98.0 & 14.4/96.3 \\
SegMark $\delta=1$ & 17.1/76.7 & 0.8/65.1 & 0.0/52.7 & 0.0/49.4 & 57.5/86.5 & 4.3/72.8 & 0.0/69.9 & 0.0/65.7 \\
SegMark $\delta=2$ & 85.7/94.9 & 59.9/91.2 & 17.7/77.4 & 2.5/64.5 & 95.8/98.5 & 88.9/96.3 & 67.8/94.3 & 35.7/91.5 \\
{XMark $\delta=2$} & {69.53/96.0} & {11.87/89.2} & {0.43/86.4} & {0/84.5} & {92.58/99.2} & {48.05/96.1} & {13.13/91.9} & {4.17/90.7} \\
\name\ $s=0.2$ & 3.9/66.9 & 0.2/61.7 & 0.0/60.3 & 0.0/57.9 & 19.5/75.5 & 0.4/65.1 & 0.0/63.4 & 0.0/61.5 \\
\name\ $s=0.4$ & 61.1/88.1 & 7.4/72.3 & 0.0/68.6 & 0.0/65.4 & 93.3/98.1 & 58.3/88.9 & 15.2/76.5 & 1.1/71.4 \\
\name\ $s=0.6$ & 96.3/99.0 & 67.4/91.1 & 36.4/83.0 & 2.8/72.2 & 99.3/99.8 & 98.3/99.5 & 86.8/96.7 & 56.4/89.1 \\
\name\ $s=0.8$ & 99.6/99.9 & 93.8/98.4 & 87.0/96.7 & 46.9/86.6 & 100.0/100.0 & 100.0/100.0 & 98.2/99.6 & 96.5/99.1 \\
\name\ $s=1.0$ & 100.0/100.0 & 99.0/99.7 & 97.2/99.2 & 80.5/95.1 & 100.0/100.0 & 100.0/100.0 & 100.0/100.0 & 99.0/99.8 \\
\bottomrule
\end{tabular*}
\end{table}

\endgroup

\newpage
\subsection{PPL Reference Table}
\noindent Table~\ref{tab:appendix-ppl-reference} collects the PPL values for all four model--dataset combinations and all methods. These PPL values follow the main-text convention and are measured under the 32-bit setting.

\begingroup
\footnotesize
\setlength{\LTcapwidth}{\linewidth}
\setlength{\tabcolsep}{7pt}
\begin{longtable}{@{}lrrrr@{\hspace{16pt}}rrrr@{}}
\caption{PPL reference table over fixed decoding lengths $\{64,128,256,512\}$.}
\label{tab:appendix-ppl-reference}\\
\toprule
 & \multicolumn{4}{c}{ASAP-essay} & \multicolumn{4}{c}{C4 RealNewsLike} \\
\cmidrule(lr){2-5}\cmidrule(lr){6-9}
Method & 64 & 128 & 256 & 512 & 64 & 128 & 256 & 512 \\
\midrule
\endfirsthead
\multicolumn{9}{@{}l}{\textit{Table~\thetable\ (continued)}} \\
\toprule
 & \multicolumn{4}{c}{ASAP-essay} & \multicolumn{4}{c}{C4 RealNewsLike} \\
\cmidrule(lr){2-5}\cmidrule(lr){6-9}
Method & 64 & 128 & 256 & 512 & 64 & 128 & 256 & 512 \\
\midrule
\endhead
\bottomrule
\endfoot
\multicolumn{9}{@{}l}{\textbf{Llama-3.1-8B}} \\*
No watermark & 10.42 & 9.79 & 9.05 & 7.87 & 9.05 & 8.77 & 8.24 & 7.87 \\*
MPAC $\delta=1$ & 12.98 & 10.92 & 10.10 & 9.34 & 10.42 & 9.63 & 9.20 & 8.77 \\*
MPAC $\delta=2$ & 15.64 & 14.46 & 13.80 & 12.56 & 13.44 & 12.37 & 11.62 & 11.26 \\*
BiMark & 13.80 & 12.97 & 11.99 & 10.58 & 11.35 & 10.92 & 10.58 & 10.10 \\*
SegMark $\delta=1$ & 11.84 & 10.26 & 9.85 & 9.03 & 10.26 & 9.49 & 8.91 & 8.25 \\*
SegMark $\delta=2$ & 14.59 & 13.47 & 12.92 & 11.71 & 13.01 & 12.18 & 11.22 & 10.57 \\*
{XMark $\delta=2$} & {11.00} & {10.40} & {9.69} & {8.86} & {9.35} & {9.05} & {8.67} & {8.51} \\*
\name\ $s=0.2$ & 10.58 & 9.79 & 9.20 & 7.86 & 9.05 & 8.63 & 8.50 & 7.86 \\*
\name\ $s=0.4$ & 11.09 & 10.26 & 9.49 & 8.37 & 9.27 & 8.91 & 8.77 & 8.31 \\*
\name\ $s=0.6$ & 11.62 & 10.75 & 10.10 & 8.77 & 10.10 & 9.71 & 9.20 & 8.91 \\*
\name\ $s=0.8$ & 12.27 & 11.44 & 10.58 & 9.34 & 10.42 & 10.10 & 9.64 & 9.12 \\*
\name\ $s=1.0$ & 12.96 & 11.99 & 11.44 & 10.09 & 10.92 & 10.58 & 10.10 & 9.86 \\
\midrule
\multicolumn{9}{@{}l}{\textbf{Gemma-2-9B}} \\*
No watermark & 10.92 & 10.26 & 9.49 & 8.50 & 9.56 & 9.05 & 8.64 & 8.31 \\*
MPAC $\delta=1$ & 11.93 & 11.54 & 10.58 & 9.63 & 10.10 & 9.79 & 9.49 & 8.91 \\*
MPAC $\delta=2$ & 15.04 & 14.46 & 13.80 & 12.76 & 13.59 & 12.65 & 11.62 & 11.09 \\*
BiMark & 14.47 & 13.38 & 12.57 & 11.27 & 11.81 & 12.00 & 10.92 & 10.42 \\*
SegMark $\delta=1$ & 12.01 & 11.48 & 9.98 & 8.63 & 9.72 & 9.43 & 9.03 & 8.75 \\*
SegMark $\delta=2$ & 14.32 & 13.17 & 12.25 & 10.98 & 12.52 & 12.11 & 11.47 & 10.58 \\*
{XMark $\delta=2$} & {11.09} & {10.63} & {9.98} & {9.18} & {9.72} & {9.32} & {8.88} & {8.45} \\*
\name\ $s=0.2$ & 10.92 & 10.26 & 9.64 & 8.64 & 9.49 & 8.91 & 8.77 & 8.24 \\*
\name\ $s=0.4$ & 11.01 & 10.18 & 9.94 & 8.91 & 9.71 & 9.12 & 8.91 & 8.24 \\*
\name\ $s=0.6$ & 11.62 & 11.44 & 10.26 & 9.19 & 9.48 & 9.45 & 9.20 & 8.74 \\*
\name\ $s=0.8$ & 12.18 & 11.62 & 10.75 & 9.94 & 10.58 & 9.94 & 9.79 & 9.27 \\*
\name\ $s=1.0$ & 12.67 & 12.18 & 11.27 & 10.42 & 10.92 & 10.42 & 9.94 & 9.49 \\
\end{longtable}
\vspace{-4mm}
\endgroup

\begingroup
\subsection{PPL evaluation}
\label{app:ppl-evaluation}
To examine sensitivity to the PPL evaluator, we score the same
Gemma-2-9B Base generations on C4 RealNewsLike using Qwen3-14B-Base and
Gemma-2-27B Base, the latter belonging to the same model family as the
generator.

Table~\ref{tab:same-family-ppl} reports median continuation PPL
separately for each evaluator.
Under Gemma-2-27B Base, \name\ at $s=0.6$ gives a PPL of 6.652, close to
6.593 without watermarking. All three \name\ strengths have lower PPL
than BiMark and the $\delta=2$ MPAC and SegMark settings under both
evaluators.

\begin{table}[H]
\centering
\footnotesize
\setlength{\tabcolsep}{10pt}
\caption{Median continuation PPL for Gemma-2-9B Base on C4 RealNewsLike,
evaluated with two separate models. Lower is better.}
\label{tab:same-family-ppl}
\begin{tabular}{lrr}
\toprule
Method & Qwen3-14B-Base & Gemma-2-27B Base \\
\midrule
No watermark & 7.069 & 6.593 \\
MPAC, $\delta=1$ & 7.692 & 7.027 \\
MPAC, $\delta=2$ & 9.215 & 8.441 \\
BiMark & 8.507 & 7.779 \\
SegMark, $\delta=1$ & 7.436 & 6.542 \\
SegMark, $\delta=2$ & 9.134 & 8.273 \\
\name, $s=0.6$ & 7.409 & 6.652 \\
\name, $s=0.8$ & 8.084 & 7.331 \\
\name, $s=1.0$ & 7.922 & 7.249 \\
\bottomrule
\end{tabular}
\end{table}
\endgroup

\begingroup
\subsection{Downstream message recovery}
\label{app:downstream-recovery}
The task-specialized BART/mBART evaluation follows prior work
\citep{feng2025bimark,chen2025improved} to assess quality preservation under
unbiased sampling. These models have low output entropy and generate short
texts, so we use 4-bit messages to evaluate downstream recovery.
\name\ uses exact soft ML decoding; message accuracy requires all four
bits to be recovered correctly.

\endgroup

\par\smallskip\noindent
\begin{minipage}{\linewidth}
\footnotesize
\captionsetup{type=table,skip=4pt,justification=raggedright,singlelinecheck=false}
\caption{Task quality and exact 4-bit message recovery on 512 outputs per task, using BART-large-CNN for summarization and mBART-large-50 for translation. Recovery entries give the number of messages recovered, the recovery rate (\%), and its 95\% Wilson confidence interval. Quality metrics are from Table~\ref{tab:downstream-main}.}
\label{tab:downstream-recovery-4bit}
\par\smallskip\centering
\setlength{\tabcolsep}{2pt}\renewcommand{\arraystretch}{1.05}
\begin{tabular*}{\linewidth}{@{\extracolsep{\fill}}lrrlrl@{}}
\toprule
& \multicolumn{3}{c}{CNN/DailyMail summarization} & \multicolumn{2}{c}{WMT16 translation} \\
\cmidrule(lr){2-4}\cmidrule(l){5-6}
Method & ROUGE-1 & BERTScore & Recovery (\%) [95\% CI] & \shortstack{Corpus\\BLEU} & Recovery (\%) [95\% CI] \\
\midrule
No watermark & 38.9 & 87.6 & --- & 15.53 & --- \\
MPAC $\delta=1$ & 38.1 & 87.4 & 171, 33.40 [29.5, 37.6] & 14.03 & 132, 25.78 [22.2, 29.7] \\
MPAC $\delta=2$ & 36.7 & 87.1 & 354, 69.14 [65.0, 73.0] & 10.92 & 267, 52.15 [47.8, 56.4] \\
BiMark & 37.5 & 87.3 & 383, 74.80 [70.9, 78.4] & 13.14 & 298, 58.20 [53.9, 62.4] \\
SegMark $\delta=1$ & 38.3 & 87.1 & 111, 21.68 [18.3, 25.5] & 13.92 & 80, 15.62 [12.7, 19.0] \\
SegMark $\delta=2$ & 36.0 & 87.4 & 290, 56.64 [52.3, 60.9] & 11.17 & 217, 42.38 [38.2, 46.7] \\
XMark $\delta=2$ & 36.87 & 87.18 & 347, 67.77 [63.6, 71.7] & 11.34 & 256, 50.00 [45.7, 54.3] \\
\name\ $s=0.6$ & 37.9 & 87.4 & 301, 58.79 [54.5, 63.0] & 15.49 & 243, 47.46 [43.2, 51.8] \\
\name\ $s=0.8$ & 38.8 & 87.5 & 378, 73.83 [69.9, 77.4] & 15.47 & 308, 60.16 [55.9, 64.3] \\
\name\ $s=1.0$ & 38.0 & 87.4 & 424, \textbf{82.81} [79.3, 85.8] & 14.27 & 354, \textbf{69.14} [65.0, 73.0] \\
\bottomrule
\end{tabular*}
\end{minipage}\par

\par\smallskip
\begingroup
\edef\downstreamBaseNumber{\number\value{table}}
\renewcommand{\thetable}{\downstreamBaseNumber\alph{table}}
\renewcommand{\theHtable}{downstream.\downstreamBaseNumber.\arabic{table}}
\setcounter{table}{0}
{\noindent Tables~\ref{tab:downstream-recovery-4bit}, \ref{tab:downstream-quality-recovery-8bit}, \ref{tab:downstream-quality-recovery-16bit}, and~\ref{tab:downstream-quality-recovery-32bit} report task quality and exact-message recovery for 4-, 8-, 16-, and 32-bit messages, respectively. For each of the three longer payloads, we generated 512 outputs per task and configuration. All four tables use the same unwatermarked reference.}

\par\smallskip\noindent
\begin{minipage}{\linewidth}
\footnotesize
\captionsetup{type=table,skip=4pt,justification=raggedright,singlelinecheck=false}
\caption{Task quality and exact 8-bit message recovery on 512 outputs per task, using BART-large-CNN for summarization and mBART-large-50 for translation. Recovery entries give the number of messages recovered, the recovery rate (\%), and its 95\% Wilson confidence interval.}
\label{tab:downstream-quality-recovery-8bit}
\par\smallskip\centering
\setlength{\tabcolsep}{2pt}\renewcommand{\arraystretch}{1.05}
\begin{tabular*}{\linewidth}{@{\extracolsep{\fill}}lrrlrl@{}}
\toprule
& \multicolumn{3}{c}{CNN/DailyMail summarization} & \multicolumn{2}{c}{WMT16 translation} \\
\cmidrule(lr){2-4}\cmidrule(l){5-6}
Method & ROUGE-1 & BERTScore & Recovery (\%) [95\% CI] & \shortstack{Corpus\\BLEU} & Recovery (\%) [95\% CI] \\
\midrule
No watermark & 38.9 & 87.6 & --- & 15.53 & --- \\
MPAC $\delta=1$ & 37.1 & 87.3 & 24, 4.69 [3.2, 6.9] & 14.54 & 22, 4.30 [2.9, 6.4] \\
MPAC $\delta=2$ & 36.8 & 87.3 & 134, 26.17 [22.6, 30.1] & 13.00 & 73, 14.26 [11.5, 17.6] \\
BiMark & 38.3 & 87.6 & 166, 32.42 [28.5, 36.6] & 15.59 & 98, 19.14 [16.0, 22.8] \\
SegMark $\delta=1$ & 37.7 & 87.4 & 12, 2.34 [1.3, 4.1] & 14.70 & 14, 2.73 [1.6, 4.5] \\
SegMark $\delta=2$ & 37.4 & 87.3 & 144, 28.12 [24.4, 32.2] & 12.33 & 55, 10.74 [8.3, 13.7] \\
XMark $\delta=2$ & 36.78 & 87.28 & 130, 25.39 [21.8, 29.3] & 13.54 & 62, 12.11 [9.6, 15.2] \\
\name\ $s=0.6$ & 38.3 & 87.5 & 119, 23.24 [19.8, 27.1] & 14.64 & 89, 17.38 [14.3, 20.9] \\
\name\ $s=0.8$ & 38.0 & 87.5 & 219, 42.77 [38.6, 47.1] & 14.80 & 149, 29.10 [25.3, 33.2] \\
\name\ $s=1.0$ & 38.7 & 87.6 & 272, \textbf{53.12} [48.8, 57.4] & 15.11 & 182, \textbf{35.55} [31.5, 39.8] \\
\bottomrule
\end{tabular*}
\end{minipage}\par

\par\smallskip\noindent
\begin{minipage}{\linewidth}
\footnotesize
\captionsetup{type=table,skip=4pt,justification=raggedright,singlelinecheck=false}
\caption{Task quality and exact 16-bit message recovery on 512 outputs per task, using BART-large-CNN for summarization and mBART-large-50 for translation. Recovery entries give the number of messages recovered, the recovery rate (\%), and its 95\% Wilson confidence interval.}
\label{tab:downstream-quality-recovery-16bit}
\par\smallskip\centering
\setlength{\tabcolsep}{2pt}\renewcommand{\arraystretch}{1.05}
\begin{tabular*}{\linewidth}{@{\extracolsep{\fill}}lrrlrl@{}}
\toprule
& \multicolumn{3}{c}{CNN/DailyMail summarization} & \multicolumn{2}{c}{WMT16 translation} \\
\cmidrule(lr){2-4}\cmidrule(l){5-6}
Method & ROUGE-1 & BERTScore & Recovery (\%) [95\% CI] & \shortstack{Corpus\\BLEU} & Recovery (\%) [95\% CI] \\
\midrule
No watermark & 38.9 & 87.6 & --- & 15.53 & --- \\
MPAC $\delta=1$ & 37.6 & 87.5 & 0, 0.00 [0.0, 0.7] & 14.95 & 1, 0.20 [0.03, 1.1] \\
MPAC $\delta=2$ & 37.0 & 87.4 & 11, 2.15 [1.2, 3.8] & 12.86 & 5, 0.98 [0.4, 2.3] \\
BiMark & 38.3 & 87.6 & 18, 3.52 [2.2, 5.5] & 14.88 & 4, 0.78 [0.3, 2.0] \\
SegMark $\delta=1$ & 37.7 & 87.6 & 0, 0.00 [0.0, 0.7] & 15.07 & 1, 0.20 [0.03, 1.1] \\
SegMark $\delta=2$ & 37.1 & 87.3 & 21, 4.10 [2.7, 6.2] & 12.45 & 10, 1.95 [1.1, 3.6] \\
XMark $\delta=2$ & 37.35 & 87.33 & 13, 2.54 [1.5, 4.3] & 13.59 & 2, 0.39 [0.1, 1.4] \\
\name\ $s=0.6$ & 38.2 & 87.6 & 14, 2.73 [1.6, 4.5] & 15.73 & 6, 1.17 [0.5, 2.5] \\
\name\ $s=0.8$ & 38.2 & 87.6 & 41, 8.01 [6.0, 10.7] & 15.68 & 21, 4.10 [2.7, 6.2] \\
\name\ $s=1.0$ & 38.2 & 87.5 & 96, \textbf{18.75} [15.6, 22.4] & 15.47 & 35, \textbf{6.84} [5.0, 9.4] \\
\bottomrule
\end{tabular*}
\end{minipage}\par

\par\smallskip\noindent
\begin{minipage}{\linewidth}
\footnotesize
\captionsetup{type=table,skip=4pt,justification=raggedright,singlelinecheck=false}
\caption{Task quality and exact 32-bit message recovery on 512 outputs per task, using BART-large-CNN for summarization and mBART-large-50 for translation. Recovery entries give the number of messages recovered, the recovery rate (\%), and its 95\% Wilson confidence interval.}
\label{tab:downstream-quality-recovery-32bit}
\par\smallskip\centering
\setlength{\tabcolsep}{2pt}\renewcommand{\arraystretch}{1.05}
\begin{tabular*}{\linewidth}{@{\extracolsep{\fill}}lrrlrl@{}}
\toprule
& \multicolumn{3}{c}{CNN/DailyMail summarization} & \multicolumn{2}{c}{WMT16 translation} \\
\cmidrule(lr){2-4}\cmidrule(l){5-6}
Method & ROUGE-1 & BERTScore & Recovery (\%) [95\% CI] & \shortstack{Corpus\\BLEU} & Recovery (\%) [95\% CI] \\
\midrule
No watermark & 38.9 & 87.6 & --- & 15.53 & --- \\
MPAC $\delta=1$ & 38.0 & 87.5 & 0, 0.00 [0.0, 0.7] & 14.61 & 0, 0.00 [0.0, 0.7] \\
MPAC $\delta=2$ & 37.2 & 87.3 & 0, 0.00 [0.0, 0.7] & 12.35 & 0, 0.00 [0.0, 0.7] \\
BiMark & 38.0 & 87.5 & 0, 0.00 [0.0, 0.7] & 15.14 & 0, 0.00 [0.0, 0.7] \\
SegMark $\delta=1$ & 38.3 & 87.5 & 0, 0.00 [0.0, 0.7] & 14.51 & 0, 0.00 [0.0, 0.7] \\
SegMark $\delta=2$ & 37.7 & 87.4 & 0, 0.00 [0.0, 0.7] & 13.07 & 0, 0.00 [0.0, 0.7] \\
XMark $\delta=2$ & 37.09 & 87.29 & 0, 0.00 [0.0, 0.7] & 12.09 & 0, 0.00 [0.0, 0.7] \\
\name\ $s=0.6$ & 38.4 & 87.5 & 0, 0.00 [0.0, 0.7] & 14.44 & 0, 0.00 [0.0, 0.7] \\
\name\ $s=0.8$ & 38.1 & 87.5 & 0, 0.00 [0.0, 0.7] & 14.67 & 0, 0.00 [0.0, 0.7] \\
\name\ $s=1.0$ & 38.4 & 87.5 & 1, \textbf{0.20} [0.03, 1.1] & 14.47 & 0, 0.00 [0.0, 0.7] \\
\bottomrule
\end{tabular*}
\end{minipage}\par
\setcounter{table}{\downstreamBaseNumber}
\endgroup
\smallskip\noindent{Across the four payload lengths, \name's task-quality scores show no consistent decline as the payload increases. At $s=1$, \name\ achieves the highest observed exact-message recovery on both tasks at 4, 8, and 16 bits. At 32 bits, only \name\ ($s=1$) recovers a full message in summarization (1/512), and all methods recover 0/512 messages in translation.}\par

\subsection{Full Basic Attack Tables}
\noindent Tables in this section report message accuracy in percent under token- and sentence-level edit attacks on the 32-bit source runs generated with requested maximum length 512 and minimum length 256. Higher values are better.
Table \ref{tab:appendix-token-attacks} shows the results under token-level edit attacks, while Table \ref{tab:appendix-sentence-attacks} shows the results under sentence-level edit attacks.

\begingroup
\footnotesize
\setlength{\LTcapwidth}{\linewidth}
\setlength{\tabcolsep}{1.7pt}
\renewcommand{\arraystretch}{0.94}
\begin{longtable}{@{}llrrrrrrr@{\hspace{6pt}}rrrrrrr@{}}
\caption{Token-level edit attacks on the 32-bit source runs generated with requested maximum length 512 and minimum length 256. Left block: Llama-3.1-8B. Right block: Gemma-2-9B. Values are message accuracy in percent, averaged over ASAP-essay and C4 RealNewsLike for each model.}
\label{tab:appendix-token-attacks}\\
\toprule
\multirow{2}{*}{Attack} & \multirow{2}{*}{Method} & \multicolumn{7}{c}{Llama-3.1-8B} & \multicolumn{7}{c}{Gemma-2-9B} \\
\cmidrule(lr){3-9}\cmidrule(lr){10-16}
 &  & 5\% & 10\% & 15\% & 20\% & 25\% & 30\% & 40\% & 5\% & 10\% & 15\% & 20\% & 25\% & 30\% & 40\% \\
\midrule
\endfirsthead
\multicolumn{16}{@{}l}{\textit{Table~\thetable\ (continued)}} \\
\toprule
\multirow{2}{*}{Attack} & \multirow{2}{*}{Method} & \multicolumn{7}{c}{Llama-3.1-8B} & \multicolumn{7}{c}{Gemma-2-9B} \\
\cmidrule(lr){3-9}\cmidrule(lr){10-16}
 &  & 5\% & 10\% & 15\% & 20\% & 25\% & 30\% & 40\% & 5\% & 10\% & 15\% & 20\% & 25\% & 30\% & 40\% \\
\midrule
\endhead
\bottomrule
\endfoot
\multirow{10}{*}{Insert} & MPAC $\delta=1$ & 1.1 & 0.2 & 0.0 & 0.0 & 0.0 & 0.0 & 0.0 & 0.6 & 0.1 & 0.0 & 0.0 & 0.0 & 0.0 & 0.0 \\*
 & MPAC $\delta=2$ & 34.0 & 16.0 & 7.2 & 2.2 & 1.3 & 0.3 & 0.0 & 39.5 & 21.7 & 9.2 & 3.5 & 1.1 & 0.4 & 0.2 \\*
 & BiMark & 47.5 & 32.8 & 21.7 & 11.2 & 6.1 & 2.0 & 0.3 & 43.9 & 31.8 & 20.1 & 10.5 & 5.0 & 1.6 & 0.3 \\*
 & SegMark $\delta=1$ & 1.2 & 0.3 & 0.0 & 0.0 & 0.0 & 0.0 & 0.0 & 1.4 & 0.0 & 0.0 & 0.0 & 0.0 & 0.0 & 0.0 \\*
 & SegMark $\delta=2$ & 66.0 & 44.3 & 25.4 & 11.5 & 5.6 & 1.7 & 0.0 & 68.2 & 48.3 & 24.6 & 10.7 & 4.9 & 1.3 & 0.0 \\*
  & {XMark $\delta=2$} & {35.8} & {21.7} & {10.0} & {4.7} & {1.4} & {0.4} & {0.1} & {34.2} & {18.4} & {8.3} & {3.6} & {1.0} & {0.4} & {0.0} \\*
 & {\name} $s=0.2$ & 0.1 & 0.0 & 0.0 & 0.0 & 0.0 & 0.0 & 0.0 & 0.0 & 0.0 & 0.0 & 0.0 & 0.0 & 0.0 & 0.0 \\*
 & {\name} $s=0.4$ & 23.1 & 9.4 & 4.5 & 1.3 & 0.2 & 0.0 & 0.0 & 19.6 & 6.8 & 2.0 & 0.6 & 0.3 & 0.0 & 0.0 \\*
 & {\name} $s=0.6$ & 78.2 & 60.8 & 41.1 & 23.7 & 10.4 & 4.9 & 0.5 & 81.2 & 62.8 & 41.4 & 21.8 & 8.7 & 3.4 & 0.2 \\*
 & {\name} $s=0.8$ & 91.7 & 86.1 & 78.4 & 63.1 & 45.8 & 27.2 & 4.3 & 95.6 & 91.6 & 81.2 & 67.4 & 46.2 & 24.8 & 3.6 \\*
 & {\name} $s=1.0$ & 94.9 & 93.2 & 89.8 & 82.1 & 71.7 & 53.4 & 19.3 & 98.8 & 97.4 & 93.7 & 87.8 & 73.7 & 53.0 & 16.0 \\
\midrule
\multirow{10}{*}{Delete} & MPAC $\delta=1$ & 0.7 & 0.4 & 0.0 & 0.0 & 0.0 & 0.0 & 0.0 & 0.5 & 0.0 & 0.0 & 0.0 & 0.0 & 0.0 & 0.0 \\*
 & MPAC $\delta=2$ & 32.7 & 14.4 & 5.1 & 2.0 & 0.2 & 0.1 & 0.0 & 38.9 & 18.8 & 5.6 & 1.9 & 0.1 & 0.2 & 0.0 \\*
 & BiMark & 46.7 & 28.8 & 18.1 & 8.3 & 4.2 & 0.9 & 0.0 & 46.9 & 30.1 & 16.3 & 6.9 & 2.8 & 0.4 & 0.0 \\*
 & SegMark $\delta=1$ & 0.9 & 0.0 & 0.0 & 0.0 & 0.0 & 0.0 & 0.0 & 0.7 & 0.0 & 0.0 & 0.0 & 0.0 & 0.0 & 0.0 \\*
 & SegMark $\delta=2$ & 65.9 & 36.5 & 21.3 & 11.0 & 5.9 & 1.6 & 0.1 & 65.6 & 40.9 & 20.7 & 9.9 & 4.7 & 0.7 & 0.0 \\*
  & {XMark $\delta=2$} & {35.4} & {19.4} & {9.1} & {3.3} & {0.4} & {0.2} & {0.0} & {33.1} & {18.8} & {6.1} & {1.8} & {0.5} & {0.0} & {0.0} \\*
 & {\name} $s=0.2$ & 0.0 & 0.1 & 0.0 & 0.0 & 0.0 & 0.0 & 0.0 & 0.0 & 0.0 & 0.0 & 0.0 & 0.0 & 0.0 & 0.0 \\*
 & {\name} $s=0.4$ & 20.3 & 7.9 & 2.1 & 0.5 & 0.0 & 0.0 & 0.0 & 16.9 & 6.3 & 1.8 & 0.6 & 0.1 & 0.0 & 0.0 \\*
 & {\name} $s=0.6$ & 77.1 & 55.4 & 30.5 & 11.9 & 3.7 & 0.7 & 0.0 & 78.7 & 54.4 & 29.0 & 12.7 & 3.5 & 0.6 & 0.1 \\*
 & {\name} $s=0.8$ & 92.0 & 84.0 & 70.8 & 49.4 & 25.3 & 9.2 & 0.3 & 95.5 & 89.5 & 72.0 & 47.9 & 23.3 & 5.6 & 0.2 \\*
 & {\name} $s=1.0$ & 95.3 & 93.5 & 86.4 & 75.2 & 53.1 & 27.0 & 1.3 & 98.5 & 96.4 & 90.4 & 75.9 & 50.9 & 25.3 & 1.0 \\
\midrule
\multirow{10}{*}{Replace} & MPAC $\delta=1$ & 0.4 & 0.0 & 0.0 & 0.0 & 0.0 & 0.0 & 0.0 & 0.7 & 0.0 & 0.0 & 0.0 & 0.0 & 0.0 & 0.0 \\*
 & MPAC $\delta=2$ & 27.4 & 10.0 & 2.0 & 0.4 & 0.0 & 0.0 & 0.0 & 33.2 & 12.5 & 2.7 & 0.3 & 0.1 & 0.1 & 0.0 \\*
 & BiMark & 45.3 & 25.4 & 12.6 & 3.4 & 0.8 & 0.4 & 0.0 & 41.8 & 21.8 & 10.4 & 2.6 & 0.5 & 0.2 & 0.0 \\*
 & SegMark $\delta=1$ & 1.4 & 0.0 & 0.0 & 0.0 & 0.0 & 0.0 & 0.0 & 0.9 & 0.0 & 0.0 & 0.0 & 0.0 & 0.0 & 0.0 \\*
 & SegMark $\delta=2$ & 63.9 & 27.8 & 10.9 & 2.7 & 0.0 & 0.0 & 0.0 & 62.2 & 31.1 & 10.2 & 1.9 & 0.1 & 0.0 & 0.0 \\*
  & {XMark $\delta=2$} & {34.2} & {15.9} & {3.7} & {0.8} & {0.2} & {0.0} & {0.0} & {30.3} & {12.8} & {3.1} & {0.7} & {0.3} & {0.0} & {0.0} \\*
 & {\name} $s=0.2$ & 0.0 & 0.0 & 0.0 & 0.0 & 0.0 & 0.0 & 0.0 & 0.1 & 0.0 & 0.0 & 0.0 & 0.0 & 0.0 & 0.0 \\*
 & {\name} $s=0.4$ & 18.9 & 4.8 & 0.9 & 0.1 & 0.0 & 0.0 & 0.0 & 15.6 & 3.9 & 0.7 & 0.0 & 0.0 & 0.0 & 0.0 \\*
 & {\name} $s=0.6$ & 73.9 & 48.0 & 20.7 & 5.5 & 1.0 & 0.0 & 0.0 & 75.5 & 49.4 & 18.9 & 4.1 & 1.3 & 0.1 & 0.0 \\*
 & {\name} $s=0.8$ & 91.2 & 80.6 & 63.1 & 33.4 & 10.4 & 1.7 & 0.0 & 94.4 & 84.8 & 60.5 & 29.7 & 8.7 & 2.0 & 0.0 \\*
 & {\name} $s=1.0$ & 94.7 & 91.4 & 81.8 & 61.3 & 28.9 & 8.3 & 0.1 & 98.8 & 95.2 & 85.2 & 60.9 & 28.8 & 6.2 & 0.1 \\
\midrule
\multirow{10}{*}{Mixed} & MPAC $\delta=1$ & 0.5 & 0.1 & 0.0 & 0.0 & 0.0 & 0.0 & 0.0 & 0.7 & 0.1 & 0.0 & 0.0 & 0.0 & 0.0 & 0.0 \\*
 & MPAC $\delta=2$ & 29.5 & 13.5 & 6.7 & 1.4 & 0.3 & 0.1 & 0.0 & 36.7 & 17.9 & 6.7 & 1.9 & 0.5 & 0.3 & 0.0 \\*
 & BiMark & 46.2 & 31.3 & 21.7 & 8.9 & 3.8 & 1.4 & 0.2 & 46.9 & 31.3 & 17.7 & 9.9 & 3.5 & 2.1 & 0.0 \\*
 & SegMark $\delta=1$ & 1.2 & 0.2 & 0.0 & 0.0 & 0.0 & 0.0 & 0.0 & 1.0 & 0.3 & 0.0 & 0.0 & 0.0 & 0.0 & 0.0 \\*
 & SegMark $\delta=2$ & 64.5 & 41.6 & 23.7 & 10.9 & 4.4 & 1.6 & 0.3 & 65.1 & 39.5 & 21.9 & 11.2 & 4.6 & 1.8 & 0.0 \\*
  & {XMark $\delta=2$} & {34.7} & {18.3} & {8.4} & {3.2} & {1.1} & {0.5} & {0.0} & {32.0} & {16.3} & {8.3} & {3.3} & {0.7} & {0.2} & {0.0} \\*
 & {\name} $s=0.2$ & 0.1 & 0.0 & 0.0 & 0.0 & 0.0 & 0.0 & 0.0 & 0.0 & 0.0 & 0.0 & 0.0 & 0.0 & 0.0 & 0.0 \\*
 & {\name} $s=0.4$ & 20.8 & 9.6 & 2.3 & 1.1 & 0.0 & 0.0 & 0.0 & 17.9 & 6.3 & 1.5 & 0.3 & 0.1 & 0.0 & 0.0 \\*
 & {\name} $s=0.6$ & 75.3 & 56.5 & 36.6 & 16.2 & 6.4 & 3.2 & 0.2 & 80.0 & 55.3 & 34.1 & 16.4 & 4.9 & 1.5 & 0.2 \\*
 & {\name} $s=0.8$ & 90.6 & 84.3 & 73.1 & 57.0 & 35.4 & 17.0 & 2.2 & 96.1 & 89.1 & 75.4 & 56.9 & 31.5 & 14.6 & 1.9 \\*
 & {\name} $s=1.0$ & 95.9 & 93.2 & 88.0 & 78.6 & 61.7 & 40.8 & 9.8 & 98.8 & 97.0 & 91.2 & 81.5 & 63.2 & 38.4 & 8.2 \\
\end{longtable}
\endgroup

\begingroup
\small
\setlength{\LTcapwidth}{\linewidth}
\setlength{\tabcolsep}{1.7pt}
\renewcommand{\arraystretch}{0.94}
\begin{longtable}{@{}llrrrrr@{\hspace{6pt}}rrrrr@{}}
\caption{Sentence-level edit attacks on the 32-bit source runs generated with requested maximum length 512 and minimum length 256. Left block: Llama-3.1-8B. Right block: Gemma-2-9B. Values are message accuracy in percent, averaged over ASAP-essay and C4 RealNewsLike for each model.}
\label{tab:appendix-sentence-attacks}\\
\toprule
\multirow{2}{*}{Attack} & \multirow{2}{*}{Method} & \multicolumn{5}{c}{Llama-3.1-8B} & \multicolumn{5}{c}{Gemma-2-9B} \\
\cmidrule(lr){3-7}\cmidrule(lr){8-12}
 &  & 10\% & 20\% & 30\% & 50\% & 75\% & 10\% & 20\% & 30\% & 50\% & 75\% \\
\midrule
\endfirsthead
\multicolumn{12}{@{}l}{\textit{Table~\thetable\ (continued)}} \\
\toprule
\multirow{2}{*}{Attack} & \multirow{2}{*}{Method} & \multicolumn{5}{c}{Llama-3.1-8B} & \multicolumn{5}{c}{Gemma-2-9B} \\
\cmidrule(lr){3-7}\cmidrule(lr){8-12}
 &  & 10\% & 20\% & 30\% & 50\% & 75\% & 10\% & 20\% & 30\% & 50\% & 75\% \\
\midrule
\endhead
\bottomrule
\endfoot
\multirow{10}{*}{Insert} & MPAC $\delta=1$ & 0.3 & 1.0 & 0.7 & 0.5 & 0.2 & 1.2 & 0.2 & 0.1 & 0.1 & 0.0 \\*
 & MPAC $\delta=2$ & 36.7 & 30.8 & 23.8 & 17.8 & 10.4 & 39.1 & 31.4 & 26.0 & 18.1 & 11.0 \\*
 & BiMark & 45.9 & 40.3 & 34.9 & 27.7 & 20.9 & 47.2 & 43.6 & 36.3 & 28.1 & 22.7 \\*
 & SegMark $\delta=1$ & 1.0 & 0.7 & 0.5 & 0.2 & 0.0 & 2.0 & 1.1 & 0.2 & 0.0 & 0.0 \\*
 & SegMark $\delta=2$ & 64.8 & 48.9 & 40.7 & 32.5 & 24.2 & 69.3 & 61.5 & 49.4 & 37.9 & 30.1 \\*
  & {XMark $\delta=2$} & {35.6} & {30.4} & {22.6} & {18.3} & {11.9} & {32.1} & {29.2} & {22.0} & {15.7} & {9.3} \\*
 & {\name} $s=0.2$ & 0.3 & 0.1 & 0.2 & 0.1 & 0.0 & 0.0 & 0.1 & 0.0 & 0.0 & 0.0 \\*
 & {\name} $s=0.4$ & 22.2 & 18.3 & 13.2 & 7.7 & 3.3 & 19.0 & 12.9 & 10.2 & 6.8 & 3.7 \\*
 & {\name} $s=0.6$ & 76.0 & 69.1 & 62.5 & 50.5 & 38.3 & 75.3 & 70.6 & 66.8 & 53.2 & 35.9 \\*
 & {\name} $s=0.8$ & 88.7 & 87.5 & 84.9 & 80.1 & 70.7 & 92.6 & 91.1 & 88.6 & 82.5 & 76.1 \\*
 & {\name} $s=1.0$ & 94.1 & 92.6 & 92.1 & 89.6 & 84.4 & 97.4 & 96.2 & 96.4 & 93.2 & 90.1 \\
\midrule
\multirow{10}{*}{Delete} & MPAC $\delta=1$ & 0.4 & 0.2 & 0.1 & 0.1 & 0.0 & 0.5 & 0.3 & 0.2 & 0.0 & 0.0 \\*
 & MPAC $\delta=2$ & 34.6 & 24.5 & 15.5 & 4.4 & 0.2 & 36.2 & 24.4 & 16.0 & 4.4 & 0.4 \\*
 & BiMark & 43.8 & 38.5 & 31.3 & 15.0 & 3.1 & 46.4 & 37.6 & 31.2 & 16.8 & 4.3 \\*
 & SegMark $\delta=1$ & 0.4 & 0.4 & 0.3 & 0.2 & 0.1 & 0.6 & 0.2 & 0.2 & 0.0 & 0.0 \\*
 & SegMark $\delta=2$ & 61.7 & 46.5 & 35.2 & 18.9 & 3.7 & 66.0 & 48.3 & 35.6 & 19.0 & 2.7 \\*
 & {XMark $\delta=2$} & {35.8} & {28.0} & {21.0} & {8.5} & {0.5} & {32.1} & {25.2} & {17.8} & {7.7} & {0.4} \\*
 & {\name} $s=0.2$ & 0.1 & 0.0 & 0.0 & 0.0 & 0.0 & 0.0 & 0.0 & 0.0 & 0.0 & 0.0 \\*
 & {\name} $s=0.4$ & 20.1 & 12.0 & 5.3 & 1.1 & 0.0 & 16.7 & 9.4 & 5.1 & 1.7 & 0.0 \\*
 & {\name} $s=0.6$ & 70.9 & 61.1 & 48.4 & 22.4 & 3.0 & 73.3 & 62.3 & 51.1 & 23.1 & 1.7 \\*
 & {\name} $s=0.8$ & 88.8 & 85.4 & 78.7 & 60.4 & 11.6 & 92.2 & 89.4 & 82.1 & 60.4 & 12.2 \\*
 & {\name} $s=1.0$ & 94.3 & 92.8 & 89.7 & 79.0 & 30.3 & 96.7 & 95.7 & 93.4 & 83.5 & 31.9 \\
\midrule
\multirow{10}{*}{Replace} & MPAC $\delta=1$ & 0.5 & 0.2 & 0.1 & 0.0 & 0.0 & 0.6 & 0.2 & 0.0 & 0.0 & 0.0 \\*
 & MPAC $\delta=2$ & 26.4 & 14.2 & 5.6 & 1.2 & 0.0 & 25.5 & 11.6 & 5.8 & 0.8 & 0.0 \\*
 & BiMark & 38.1 & 26.2 & 13.6 & 2.1 & 0.2 & 38.0 & 26.1 & 15.0 & 3.6 & 0.0 \\*
 & SegMark $\delta=1$ & 1.1 & 0.6 & 0.4 & 0.1 & 0.0 & 0.9 & 0.5 & 0.0 & 0.0 & 0.0 \\*
 & SegMark $\delta=2$ & 57.5 & 30.3 & 15.3 & 2.4 & 0.0 & 59.2 & 30.4 & 18.4 & 2.1 & 0.0 \\*
  & {XMark $\delta=2$} & {27.5} & {16.6} & {7.8} & {0.4} & {0.0} & {25.3} & {13.1} & {6.1} & {0.7} & {0.0} \\*
 & {\name} $s=0.2$ & 0.0 & 0.0 & 0.0 & 0.0 & 0.0 & 0.0 & 0.0 & 0.0 & 0.0 & 0.0 \\*
 & {\name} $s=0.4$ & 14.7 & 5.3 & 1.8 & 0.1 & 0.0 & 10.8 & 4.3 & 0.9 & 0.0 & 0.0 \\*
 & {\name} $s=0.6$ & 63.1 & 44.7 & 23.0 & 3.4 & 0.0 & 65.6 & 43.6 & 23.4 & 1.9 & 0.0 \\*
 & {\name} $s=0.8$ & 84.9 & 75.7 & 58.9 & 15.5 & 0.2 & 89.0 & 80.4 & 61.0 & 18.4 & 0.4 \\*
 & {\name} $s=1.0$ & 92.2 & 87.1 & 76.7 & 37.1 & 0.7 & 95.4 & 91.8 & 82.1 & 38.7 & 1.2 \\
\midrule
\multirow{10}{*}{Mixed} & MPAC $\delta=1$ & 0.6 & 0.1 & 0.1 & 0.0 & 0.0 & 0.4 & 0.1 & 0.0 & 0.2 & 0.0 \\*
 & MPAC $\delta=2$ & 32.1 & 23.6 & 15.6 & 6.7 & 1.5 & 32.5 & 23.6 & 15.8 & 6.9 & 1.7 \\*
 & BiMark & 41.5 & 36.4 & 29.6 & 16.4 & 7.8 & 43.0 & 36.4 & 31.1 & 17.4 & 8.6 \\*
 & SegMark $\delta=1$ & 0.5 & 0.2 & 0.3 & 0.0 & 0.0 & 0.9 & 0.5 & 0.2 & 0.1 & 0.0 \\*
 & SegMark $\delta=2$ & 62.8 & 47.3 & 35.6 & 19.2 & 8.5 & 66.2 & 47.8 & 35.1 & 18.1 & 8.5 \\*
  & {XMark $\delta=2$} & {36.1} & {24.9} & {18.4} & {9.3} & {2.1} & {31.4} & {23.1} & {16.6} & {6.6} & {3.4} \\*
 & {\name} $s=0.2$ & 0.1 & 0.0 & 0.0 & 0.0 & 0.0 & 0.1 & 0.0 & 0.1 & 0.0 & 0.0 \\*
 & {\name} $s=0.4$ & 19.0 & 11.1 & 6.6 & 2.4 & 0.6 & 15.4 & 8.9 & 4.4 & 2.4 & 0.7 \\*
 & {\name} $s=0.6$ & 70.6 & 60.0 & 47.5 & 29.7 & 11.8 & 72.8 & 61.4 & 50.5 & 30.3 & 10.8 \\*
 & {\name} $s=0.8$ & 88.0 & 84.0 & 79.5 & 63.5 & 39.2 & 91.6 & 87.4 & 81.8 & 66.1 & 42.2 \\*
 & {\name} $s=1.0$ & 93.2 & 91.2 & 87.7 & 80.6 & 62.6 & 97.2 & 94.8 & 93.4 & 85.2 & 65.1 \\
\end{longtable}
\endgroup

\clearpage
\section{Watermarked Generation Example under Llama-3.1-8B}

\begingroup
\setlength{\parskip}{0pt}
\definecolor{ExamplePromptBg}{HTML}{F5F7FA}
\definecolor{ExamplePromptText}{HTML}{536173}
\definecolor{ExampleNoWmBg}{HTML}{EAF3FF}
\definecolor{ExampleNoWmText}{HTML}{245B8F}
\definecolor{ExampleWmBg}{HTML}{F1EAFE}
\definecolor{ExampleWmText}{HTML}{6A4C9C}
\NewDocumentCommand{\ExampleBox}{m m m +m}{%
\par\addvspace{3pt}\noindent\begingroup\setlength{\fboxsep}{5pt}%
\colorbox{#1}{\parbox{\dimexpr\linewidth-2\fboxsep\relax}{%
\footnotesize\setlength{\parskip}{2pt}\textbf{\textcolor{#2}{#3}}\par\nobreak#4}}%
\endgroup\par}

\ExampleBox{ExamplePromptBg}{ExamplePromptText}{Prompt (C4 RealNewsLike)}{%
In all the hubbub over what shape the new Peace Bridge should take, the Niagara Falls Bridge Commission thinks there's an important fact being overlooked. The Peace Bridge is only one of four bridges in the region carrying traffic between the United States and Canada, and the commission runs the other three.}

\ExampleBox{ExampleNoWmBg}{ExampleNoWmText}{No-Watermark Generation}{%
So how does a bridge commission handle a situation where one bridge is getting a \$450 million overhaul and another bridge is in dire need of repair? Let me tell you.
This is actually a pretty good question. As the Buffalo News points out, the commission has no money to spend on anything, even if it wanted to. Every dollar the commission makes goes toward maintenance on the four bridges, and in recent years, the bridges have needed a lot of maintenance, mostly in the form of rust removal and repair.
So the bridges are in dire need of repair, and the commission has no money to do it. What can they do? Why, just cut people's salary, of course. Now, most of us wouldn't call it a cut, but a reduction in ``non-essential overtime and other employment expenses.'' But really, that's a cut, right?
The other bridges in the region are carrying a heavier load of traffic these days than they used to, and the Peace Bridge is the only one with the money to undergo expansion. What the commission has proposed is to put half of the money from the expanded Peace Bridge into the coffers, and to use that money to improve the other three bridges. If everything is approved by the governments, the commission hopes to build\dots}

\ExampleBox{ExampleWmBg}{ExampleWmText}{Watermarked Generation}{%
But all four are in bad shape, and there's no good option for keeping them open and replacing the old structures.
In a recent presentation to Mayor Paul Dyster and the Buffalo Common Council, Mark Reesor, the commission's director of facilities, engineering and river projects, outlined a nearly billion-dollar project of massive construction and environmental upgrading. Reesor and his commission counterparts in Lewiston are more than a little nervous about all the attention being lavished on one bridge.
``We feel there is a lack of appreciation for the overall impact on us if only the Peace Bridge is replaced,'' says Lewiston Commission spokesman Larry Pelura.
``This is a regional issue,'' says Reesor. ``All four bridges need to be addressed as a whole.''
In 1999, the commission replaced the tolled Lewiston-Queenston Bridge, between Lewiston and Niagara-on-the-Lake, at a cost of \$430 million. It's a massive, 20-lane span designed to last at least 75 years. Its big, heavy cantilevered towers, painted in bold colors, are not unlike the Peace Bridge's own big, heavy cantilevered towers, but the Lewiston-Queenston Bridge's were easier to construct and cost a lot less.
``The Peace Bridge\ldots}

\par\addvspace{8pt}
\ExampleBox{ExamplePromptBg}{ExamplePromptText}{Prompt (ASAP Essay)}{%
This year I tried out for the @NUM1 grade volleyball team for my school. There were so many girls trying out that I was nervous about what team I was going to get on or if I even would make a team. So I worked my hardest and figured that, since I had experience from the other teams I was on before, I was now confident I would make the team.}

\ExampleBox{ExampleNoWmBg}{ExampleNoWmText}{No-Watermark Generation}{%
When I made it I had so much faith in myself I knew I could do it again. As the season progressed I played better and better and did everything the coach asked me to.

When the tournament came around I knew it was all about focus and determination. When the tournament got to me I was going to prove to myself that I could do this. Even when my team lost I was still happy for them and we came out second.}

\ExampleBox{ExampleWmBg}{ExampleWmText}{Watermarked Generation}{%
\footnotesize
I showed up the first day and tried my best, but to my surprise I did not make the team. I was very upset and cried to myself for a little while, but later I got used to not playing with the team. The team was doing very well, and I was really nervous because if I did not get picked to play with them, what was I going to do? Then I got picked to play with them as a substitute. I learned to work my hardest so that I would get to play volleyball this year. I have never worked so hard for something before. I was sad at first and scared that I would not make the team, but when I worked hard I got the opportunity to finally play, and this has been the best year of my volleyball career so far!

I never expected things to turn around the way they did this year. I learned in this process to keep my head up no matter what happens in life. Just because you do not get picked the first time does not mean you cannot get in later. Things will happen for the best! Practice is also the key. If you work your hardest, anything can happen!}
\endgroup

\end{document}